\documentclass[letterpaper]{article} % DO NOT CHANGE THIS
\usepackage[preprint]{aaai2027}
\usepackage[hyphens]{url} % DO NOT CHANGE THIS
\usepackage{graphicx} % DO NOT CHANGE THIS
\usepackage{natbib} % DO NOT CHANGE THIS
\usepackage{caption} % DO NOT CHANGE THIS
\usepackage{amsmath,amssymb,amsfonts,amsthm,mathtools}
\usepackage{booktabs}
\usepackage{enumitem}
\usepackage[ruled,vlined,linesnumbered]{algorithm2e}

\newtheorem{theorem}{Theorem}[section]
\newtheorem{lemma}[theorem]{Lemma}

\newtheorem{definition}[theorem]{Definition}
\newtheorem{example}[theorem]{Example}

\newcommand{\bP}{\mathbf{P}}
\newcommand{\bX}{\mathbf{X}}

\newcommand{\MMS}{\ensuremath{\mathrm{MMS}}}

\newcommand{\NW}{\ensuremath{\mathrm{NW}}}
\newcommand{\card}[1]{\lvert #1\rvert}

\DontPrintSemicolon

\title{Fairness Guarantees for Bivalued Submodular Valuations:\\Nash Welfare and Maximin Shares}
\author{
    Zehan Lin\textsuperscript{\rm 1},
    Shengwei Zhou\textsuperscript{\rm 2}
}
\affiliations{
    \textsuperscript{\rm 1}University of Macau\\
    \textsuperscript{\rm 2}Nanyang Technological University\\
    yc47490@um.edu.mo, s.arthur.zhou@gmail.com
}

\begin{document}
\maketitle

\begin{abstract}
    We study the fair allocation of indivisible goods under binary submodular (matroid-rank) valuations and bivalued $\{1,k\}$-submodular valuations for any real ratio $k>1$, providing a tight characterization of the fairness guarantees of Maximum Nash Welfare (MNW) allocations with respect to EFX, PMMS, and MMS.
    In contrast to binary and bivalued additive valuations, where MNW achieves EFX (with suitable tie-breaking for binary valuations), we show that an arbitrary MNW allocation under binary submodular valuations can violate EFX even when positive Nash welfare is attainable.
    Nevertheless, every MNW allocation with positive Nash welfare guarantees tight $1/3$-EFX, and every MNW allocation guarantees tight $1/2$-MMS and $1/2$-PMMS.
    For $\{1,k\}$-submodular valuations, we establish tight $k$-dependent EFX, PMMS, and MMS bounds for every real $k>1$, yielding tight uniform guarantees of $1/2$-EFX, $1/2$-PMMS, and $2/5$-MMS.
    Beyond MNW, we exploit the matroid-rank decomposition of $\{1,k\}$-submodular valuations to compute MMS allocations in polynomial time for integer $k$ and to obtain a $1/\sqrt{2}$-MMS allocation for every real $k>1$.
\end{abstract}

\section{Introduction}
Fair division is a classical problem originating from the work of \citet{steinhaus1948problem}. 
In this paper, we study the indivisible goods setting: allocating a set $M$ of $m$ goods among a set $N$ of $n$ agents, where each agent $i \in N$ has a valuation function $v_i$, and an allocation $\bX = (X_1, \ldots, X_n)$ assigns agent $i$ a bundle $X_i$ of value $v_i(X_i)$.
Unfortunately, envy-freeness (EF), where no agent prefers another agent's bundle over her own, is not guaranteed to exist for indivisible goods.
Therefore, the literature has studied two families of relaxations.

Among comparison-based notions, \emph{envy-freeness up to one good} (EF1) requires any envy from agent $i$ toward agent $j$ to vanish after removing \emph{some} good from $X_j$.
A substantially stronger notion is \emph{envy-freeness up to any good} (EFX), which requires that envy disappear after removing \emph{any} good from $X_j$.
Beyond comparison-based notions, share-based criteria set explicit utility thresholds for agents.
The \emph{maximin share} (MMS) is the largest value an agent can guarantee by partitioning $M$ into $n$ bundles and receiving the least-preferred one.
The \emph{pairwise maximin share} (PMMS) applies this principle locally to every pair of agents, re-partitioning the union of their two bundles.

\paragraph{Maximum Nash Welfare Allocations.}
The Maximum Nash Welfare (MNW) rule, which maximizes the geometric mean $\NW(\bX)=(\prod_{i\in N}v_i(X_i))^{1/n}$,\footnote{It can be extended lexicographically when positive Nash welfare is unattainable.} serves as a cornerstone in fair division for balancing fairness and efficiency.
Under additive valuations, \citet{journals/teco/CaragiannisKMPS19} showed that every MNW allocation was Pareto optimal and EF1, while also providing strong approximate MMS and PMMS guarantees.
In structured additive domains, \citet{journals/tcs/AmanatidisBFHV21} proved that an MNW allocation satisfying EFX could be computed for binary valuations ($\{0,1\}$), and that every MNW allocation was EFX for bivalued valuations ($\{1,k\}$ with $k>1$).
\citet{corr/LinWZ26} further established tight EFX, PMMS, and MMS bounds for MNW across bivalued additive settings, including $2/3$-MMS and $6/7$-PMMS for $\{1,k\}$ valuations (and exact PMMS for integer $k$).

However, beyond additive valuations, this picture changes significantly.
For general submodular valuations, \citet{journals/teco/CaragiannisKMPS19} showed that MNW guaranteed $1/2$-EF1.
For \emph{binary submodular} (or \emph{matroid-rank}) valuations, \citet{journals/teco/BenabbouCIZ21} established that nonredundant MNW allocations satisfied EF1 (where a good is redundant if its removal does not decrease its owner's utility), and \citet{conf/atal/BarmanV21} computed welfare-maximizing MMS and partial PMMS allocations in polynomial time.
However, in sharp contrast to the additive setting, an arbitrary complete MNW allocation need not be EFX.\footnote{
    \citet{conf/wine/CousinsVZ23a} stated that MNW allocations were known to be EFX under binary submodular valuations, citing \citet{conf/aaai/BabaioffEF21}.
    However, \citet{conf/aaai/BabaioffEF21} established EFX only for a specific nonredundant allocation whose utility profile maximized Nash welfare.
    As we show in Section~\ref{sec:matroid-rank}, arbitrary MNW allocations may violate EFX.
}
\citet{conf/wine/CousinsVZ23a} also introduced \emph{bivalued submodular valuations}, whose marginal values lie in $\{1,k\}$ for a common real ratio $k>1$.
This class generalizes bivalued additive valuations and approaches binary submodular valuations as $k\to\infty$.
For integer $k$, they proved that MNW guaranteed $2/5$-MMS but could fail EF1 and hence EFX.
This left open whether the MMS bound extended to noninteger $k$, what tight EFX and PMMS guarantees MNW could achieve across both classes, and whether stronger MMS allocations could be computed directly beyond MNW.

\subsection{Our Contributions and Technique}
In this work, we characterize the fairness guarantees of MNW allocations under binary and bivalued submodular valuations, and design polynomial-time MMS algorithms for $\{1,k\}$-submodular valuations that substantially outperform MNW.
We summarize the approximation ratios of MNW in Table~\ref{tab:mnw-fairness}.

\begin{table}[t]
    \centering
    \setlength{\tabcolsep}{5pt}
    \renewcommand{\arraystretch}{1.15}
    \begin{tabular}{@{}lccc@{}}
        \toprule
        \textbf{Valuation class} & \textbf{EFX} & \textbf{PMMS} & \textbf{MMS} \\
        \midrule
        Binary submodular &
        \begin{tabular}{@{}c@{}}$1/3$\\{\scriptsize (Thm.~\ref{theorem:binary-mnwefx})}\end{tabular} &
        \begin{tabular}{@{}c@{}}$1/2$\\{\scriptsize (Thm.~\ref{thm:mnw-half-mms-pmms})}\end{tabular} &
        \begin{tabular}{@{}c@{}}$1/2$\\{\scriptsize (Thm.~\ref{thm:mnw-half-mms-pmms})}\end{tabular} \\
        \addlinespace[4pt]
        Bivalued submodular &
        \begin{tabular}{@{}c@{}}$1/2$\\{\scriptsize (Thm.~\ref{thm:tight-efx})}\end{tabular} &
        \begin{tabular}{@{}c@{}}$1/2$\\{\scriptsize (Thm.~\ref{thm:bivalued-mms-pmms})}\end{tabular} &
        \begin{tabular}{@{}c@{}}$2/5^{*}$\\{\scriptsize (Thm.~\ref{thm:bivalued-mms-pmms})}\end{tabular} \\
        \bottomrule
    \end{tabular}
    \caption{Tight uniform fairness guarantees of MNW allocations.
        The $2/5$-MMS bound ($*$) was established by \citet{conf/wine/CousinsVZ23a} for integer $k$ and is extended to all real $k>1$ in Theorem~\ref{thm:bivalued-mms-pmms}.
        The binary EFX bound assumes positive Nash welfare.}
    \label{tab:mnw-fairness}
\end{table}

\paragraph{Tight Fairness Guarantees for MNW.}
All six uniform bounds in Table~\ref{tab:mnw-fairness} are tight, while for $\{1,k\}$-submodular valuations our theorems provide exact guarantees parameterized by $k>1$.
Interestingly, binary submodular valuations admit a weaker EFX guarantee ($1/3$ vs.\ $1/2$) yet a stronger MMS guarantee ($1/2$ vs.\ $2/5$) than $\{1,k\}$-submodular valuations.
This contrast shows that redundant goods can affect EFX comparisons even though they do not contribute to their recipients' utilities.
To the best of our knowledge, these are the first PMMS bounds beyond additive valuations, complementing the additive guarantees of \citet{journals/teco/CaragiannisKMPS19} and \citet{corr/LinWZ26}.

\paragraph{Constructive MMS Allocations Beyond MNW.}
We next ask whether MMS guarantees are achievable for $\{1,k\}$-submodular valuations beyond MNW.
While MMS allocations are computable for binary submodular valuations~\cite{conf/atal/BarmanV21}, extending this result to $\{1,k\}$-submodular valuations is challenging because each good contributes both a baseline value of $1$ and a rank bonus of $k-1$ across arbitrarily overlapping matroids.
We overcome this by selecting pairwise disjoint independent sets, called \emph{independent cores}, that minimize the total number of goods needed to reach each agent's target value.
For every integer $k\ge 2$, this framework computes an exact MMS allocation in polynomial time (Theorem~\ref{thm:algorithmic-exact-mms}).
For every real $k>1$, computing an exact MMS allocation at the adjacent integer $d\in\{\lfloor k\rfloor,\lceil k\rceil\}$ that maximizes $\min\{d,k\}/\max\{d,k\}$ yields a $1/\sqrt{2}$-MMS allocation (Theorem~\ref{thm:algorithmic-rounded-mms}), improving on MNW's $2/5$-MMS bound.

\paragraph{Technical Overview.}
Our analysis relies on two main ingredients.
First, every $\{1,k\}$-submodular valuation decomposes as $v_i(S)=\card{S}+(k-1) \cdot r_i(S)$ for a matroid-rank function $r_i$.
For MNW allocations, single-item Nash-product transfers and submodularity bound the sum of agent $i$'s marginal gains over $X_j\setminus\{g\}$ by $v_i(X_i)$ whenever $v_i(g\mid X_i)>0$.
Together with the rank decomposition and closure-based counting, this aggregate transfer bound yields our tight EFX, PMMS, and MMS guarantees.
Second, for constructive MMS allocations under integer $k$, each agent's bundle requirement reduces to a discretely convex \emph{completion cost} in terms of her core size.
By Edmonds' matroid-union theorem, feasible core-size vectors form an integral polymatroid, so a greedy routine with matroid-intersection feasibility checks minimizes total completion cost.
The average of the core sizes across each agent's $n$-copy MMS problem is fractionally feasible for the $n$ original agents, so polymatroid integrality yields an MMS allocation.

\subsection{Related Work}
Due to the vast literature on fair division, we focus only on results most closely related to MNW, MMS, and PMMS under submodular valuations, and refer the reader to the surveys by \citet{journals/sigecom/AzizLMW22} and \citet{journals/ai/AmanatidisABFLMVW23} for a comprehensive overview.

\paragraph{Matroid-Rank Valuations.}
Prior work studied fair allocation under matroid-rank valuations.
\citet{conf/atal/ViswanathanZ23,journals/teco/ViswanathanZ25} developed polynomial-time frameworks for optimizing a broad class of fairness and welfare objectives in this domain.
In the setting of unequal entitlements, \citet{journals/mss/SuksompongT23} analyzed monotonicity and strategyproofness, while \citet{journals/scw/MontanariSST25} introduced weighted envy-freeness notions for matroid-rank and general submodular valuations.
For unweighted agents, prior work established EF1 for nonredundant MNW allocations, EFX for a specific Nash-welfare maximizer, and polynomial-time algorithms for MMS and partial PMMS allocations~\cite{journals/teco/BenabbouCIZ21,conf/aaai/BabaioffEF21,conf/atal/BarmanV21,conf/aaai/BarmanV22}.
% Our results complement these existential and algorithmic findings by characterizing the fairness guarantees satisfied by \emph{every} MNW allocation.

\paragraph{Computation of MNW under Submodular Valuations.}
For general submodular valuations, approximation ratios for maximizing Nash welfare improved from $O(n\log n)$~\cite{conf/soda/GargKK20} to $380$~\cite{conf/focs/LiV21}, $4+\epsilon$~\cite{conf/stoc/GargHLVV23}, and most recently $3.56+\epsilon$ even with unequal weights~\cite{conf/stoc/BeiFHLZ26}.
Several works also gave exact algorithms for structured subclasses: \citet{conf/aaai/BabaioffEF21} computed a Lorenz-dominating allocation for matroid-rank valuations, \citet{journals/teco/ViswanathanZ25} unified prioritized Lorenz dominance and weighted Nash welfare, and \citet{conf/wine/CousinsVZ23a} gave an exact algorithm for factored $\{1,k\}$-submodular valuations.

\paragraph{MMS and PMMS Allocations.}
Since exact MMS allocations may fail to exist under additive valuations~\cite{journals/jacm/KurokawaPW18}, prior work improved the approximation guarantee from $2/3$~\cite{journals/jacm/KurokawaPW18} to $7/9$~\cite{journals/mor/GhodsiHSSY21,journals/ai/GargT21,conf/soda/AkramiG24,conf/soda/HeidariKSS26,huang2025fptas}.
For general monotone submodular valuations, prior work established polynomial-time computation of $1/3$-MMS allocations and an upper bound of $3/4$ on the achievable guarantee~\cite{journals/ai/GhodsiHSSY22}.
In restricted submodular domains, MMS allocations were shown to exist for matroid-rank valuations~\cite{conf/atal/BarmanV21}, and MNW was shown to guarantee $2/5$-MMS for integer-ratio bivalued submodular valuations~\cite{conf/wine/CousinsVZ23a}.
PMMS allocations were shown not to exist in some instances with general monotone valuations~\cite{conf/aaai/ByrkaMP26} and even in additive instances~\cite{corr/Aziz26,corr/Golz26,corr/BeiLLLT26}.
For additive goods, \citet{kurokawa2017algorithms} established a $(\sqrt{17}-1)/4\approx 0.781$-PMMS guarantee, while \citet{corr/LinWZ26} proved that MNW guaranteed $6/7$-PMMS on $\{1,k\}$ instances and exact PMMS for integer $k$.
Beyond additivity, \citet{conf/atal/BarmanV21} showed how to compute welfare-maximizing \emph{partial} PMMS allocations for matroid-rank valuations.

% \paragraph{Organization.}
% Section~\ref{sec:prelim} introduces the formal model, fairness notions, and matroid-rank decomposition.
% Sections~\ref{sec:matroid-rank} and~\ref{sec:submodular} establish our tight MNW fairness guarantees for binary and bivalued submodular valuations, respectively.
% Section~\ref{sec:algorithmic-mms} presents our polynomial-time MMS algorithms, and Section~\ref{sec:conclusion} concludes with open problems.

\section{Preliminaries}\label{sec:prelim}
We study the problem of fairly allocating a set of $m$ indivisible goods, denoted by $M$, among a group of $n\ge 2$ agents $N$ (as the case $n=1$ is trivial).
We refer to any subset of goods $S\subseteq M$ as a \emph{bundle}.
An \emph{allocation} $\bX=(X_1,\ldots,X_n)$ is an ordered partition of $M$ into $n$ possibly empty disjoint bundles, where agent $i$ receives bundle $X_i$.
Each agent $i\in N$ is associated with a valuation function $v_i:2^M\to\mathbb{R}_{\ge 0}$ that is normalized ($v_i(\emptyset)=0$) and monotone ($v_i(S)\le v_i(T)$ whenever $S\subseteq T$).
For any bundle $S\subseteq M$ and good $g\in M\setminus S$, we write $v_i(g\mid S)=v_i(S\cup\{g\})-v_i(S)$ for the marginal value of $g$ given $S$.

\begin{definition}[Submodularity]
    A valuation $v_i$ is \emph{submodular} if its marginal values are nonincreasing, i.e., $v_i(g\mid S)\ge v_i(g\mid T)$ for all $S\subseteq T\subseteq M$ and all $g\in M\setminus T$.
\end{definition}

A submodular valuation is called \emph{binary submodular} if every marginal value $v_i(g\mid S)$ belongs to $\{0,1\}$.
Since submodular marginals depend on the bundle $S$, we define bivaluedness via contextual rather than singleton marginals.

\begin{definition}[$\{1,k\}$-submodular valuations]\label{def:bivalued-submodular}
    A valuation $v_i$ is \emph{$\{1,k\}$-submodular} (or \emph{bivalued submodular}) if it is submodular and satisfies
    \begin{equation*}
        v_i(g\mid S)\in\{1,k\}
        \qquad
        \text{for all }S\subseteq M\text{ and }g\in M\setminus S.
    \end{equation*}
    An instance is called \emph{$\{1,k\}$-submodular} if every agent has a $\{1,k\}$-submodular valuation for the same real ratio $k>1$.
\end{definition}

\subsection{Fairness Notions and MNW}

To evaluate the fairness of allocations, we formally introduce the share-based and envy-based fairness notions studied in this paper.
For any bundle $T\subseteq M$ and integer $q\geq 1$, let $\mu_i(T,q)$ denote the maximum value that agent $i$ can guarantee by partitioning $T$ into $q$ bundles and receiving a least-valued bundle:
\begin{equation*}
    \mu_i(T,q)=
    \max_{\bP}\left\{\min_{j\in[q]}\{v_i(P_j)\}\right\},
\end{equation*}
where the maximum is taken over all partitions $\bP=(P_1,\ldots,P_q)$ of $T$ into $q$ possibly empty bundles.
The maximin share of agent $i$ is given by $\MMS_i=\mu_i(M,n)$.

\begin{definition}[$\alpha$-MMS and $\alpha$-PMMS]
    For any $\alpha\in(0,1]$, an allocation $\bX$ is \emph{$\alpha$-MMS} if $v_i(X_i)\ge \alpha \cdot \MMS_i$ for every $i\in N$, and \emph{$\alpha$-PMMS} if $v_i(X_i)\ge \alpha \cdot \mu_i(X_i\cup X_j,2)$ for all $i,j\in N$.
\end{definition}

\begin{definition}[EF, EF1, and EFX]
    An allocation $\bX$ is \emph{envy-free} (EF) if $v_i(X_i)\ge v_i(X_j)$ for all $i,j\in N$.
    For any $\alpha\in(0,1]$, an allocation $\bX$ is
    \begin{itemize}[leftmargin=*,nosep]
        \item $\alpha$-\emph{envy-free up to one good} ($\alpha$-EF1) if, for all $i,j\in N$, either $X_j=\emptyset$ or there exists $g\in X_j$ such that $v_i(X_i)\ge \alpha \cdot v_i(X_j\setminus\{g\})$, and
        \item $\alpha$-\emph{envy-free up to any good} ($\alpha$-EFX) if, for all $i,j\in N$, either $X_j=\emptyset$ or $v_i(X_i)\ge \alpha \cdot v_i(X_j\setminus\{g\})$ for every good $g\in X_j$.
    \end{itemize}
\end{definition}

When $\alpha=1$, we omit the prefix $\alpha$ and simply refer to an allocation as MMS, PMMS, EF1, or EFX.

\begin{definition}[Nash welfare]\label{def:nash-welfare}
    The Nash welfare of an allocation $\bX$ is the geometric mean of the agents' utilities,
    \begin{equation*}
        \NW(\bX)=\left(\prod_{i\in N}v_i(X_i)\right)^{1/n}.
    \end{equation*}
\end{definition}

Since the exponent $1/n$ does not alter the set of maximizers, we work directly with the Nash product $\prod_{i\in N}v_i(X_i)$ throughout our analysis.
We write $N^+(\bX)=\{i\in N:v_i(X_i)>0\}$ for the set of agents receiving positive utility under $\bX$.
When positive Nash welfare is unattainable, we adopt the standard lexicographic extension: an allocation $\bX$ is a \emph{maximum Nash welfare (MNW) allocation} if it first maximizes $\card{N^+(\bX)}$ and, subject to this, maximizes $\prod_{i\in N^+(\bX)}v_i(X_i)$.

We conclude this subsection with a shared transfer bound for MNW allocations across both valuation classes.

\begin{lemma}\label{lem:transfer-sum}
    Under binary or $\{1,k\}$-submodular valuations, for any MNW allocation $\bX$, $i\neq j$, and $g\in X_j$ with $v_i(g\mid X_i)>0$, we have $\sum_{e\in X_j\setminus\{g\}}v_i(e\mid X_i)\leq v_i(X_i)$.
\end{lemma}

\begin{proof}
    For each $e\in X_j$, we set $p_e=v_i(e\mid X_i)$, $q_e=v_j(e\mid X_j\setminus\{e\})$, and $X_j^+=\{e\in X_j:p_e>0\}$.
    For every $e\in X_j^+$, we must have $q_e>0$, since otherwise transferring $e$ from $X_j$ to $X_i$ would increase agent $i$'s utility at no cost to agent $j$ and improve the lexicographic MNW objective.
    Moreover, if $v_j(X_j)-q_e>0$, then $v_i(X_i)>0$ as well, since otherwise that transfer would increase $\card{N^+(\bX)}$.
    The Nash-product comparison gives
    \begin{equation*}
        \bigl(v_i(X_i)+p_e\bigr) \cdot \bigl(v_j(X_j)-q_e\bigr)\leq v_i(X_i) \cdot v_j(X_j)
    \end{equation*}
    and hence $p_e \cdot (v_j(X_j)-q_e)\leq v_i(X_i) \cdot q_e$, which also holds when $v_j(X_j)-q_e=0$.
    By submodularity, each removal loss $q_e$ is at most the marginal gain of $e$ in any ordering of $X_j$, so $\sum_{e\in X_j}q_e\leq v_j(X_j)$.

    For a given $g\in X_j^+$, we choose $e'\in X_j^+$ with smallest $q_{e'}$, breaking ties by largest $p_{e'}$.
    This choice maximizes $p_e/q_e$ over $X_j^+$: indeed, $q_e=q_{e'}$ implies $p_e\leq p_{e'}$, while $q_e>q_{e'}$ requires $q_e=k$ and $q_{e'}=1$, giving $p_e/q_e\leq 1\leq p_{e'}/q_{e'}$.
    Since $p_e=0$ for $e\in X_j\setminus X_j^+$ and $q_{e'}\leq q_g$, we obtain
    \begin{align*}
        \sum_{e\in X_j\setminus\{g\}}p_e
        &\leq \frac{p_{e'}}{q_{e'}} \cdot \bigl(v_j(X_j)-q_g\bigr)\\
        &\leq \frac{p_{e'}}{q_{e'}} \cdot \bigl(v_j(X_j)-q_{e'}\bigr)
        \leq v_i(X_i). \qedhere
    \end{align*}
\end{proof}

\subsection{Matroid Rank Functions}

Before proceeding to our main results, we recall several standard matroid concepts that will be used throughout our proofs and algorithms.

\begin{definition}[Matroid and rank]
    A \emph{matroid} is a pair $\mathcal{M}=(M,\mathcal{I})$, where $\mathcal{I}\subseteq 2^M$ is a nonempty family of \emph{independent} sets satisfying:
    \begin{enumerate}[label=(\roman*),leftmargin=*,nosep]
        \item If $I\in\mathcal{I}$ and $J\subseteq I$, then $J\in\mathcal{I}$.
        \item If $I,J\in\mathcal{I}$ and $\card{I}<\card{J}$, then there exists $g\in J\setminus I$ such that $I\cup\{g\}\in\mathcal{I}$.
    \end{enumerate}
    For every $S\subseteq M$, the rank of $S$ is defined as
    \begin{equation*}
        r(S)=\max\bigl\{\card{I}:I\subseteq S,\ I\in\mathcal{I}\bigr\}.
    \end{equation*}
    A \emph{basis} of $S$ is an inclusion-wise maximal independent subset of $S$, and every basis of $S$ has cardinality $r(S)$.
\end{definition}

\begin{definition}[Closure, loops, and parallel goods]
    For any subset $S\subseteq M$, its closure in $\mathcal{M}$ is defined as
    \begin{equation*}
        \operatorname{cl}(S)=\{g\in M:r(S\cup\{g\})=r(S)\}.
    \end{equation*}
    A good $g$ is a \emph{loop} if $r(\{g\})=0$, and two distinct non-loop goods $g,h$ are \emph{parallel} if $r(\{g,h\})=1$.
\end{definition}

A \emph{partition matroid} is defined by a partition $(P_1,\ldots,P_q)$ of $M$ together with nonnegative integer capacities $b_1,\ldots,b_q$, where a set $I\subseteq M$ is independent if and only if $\card{I\cap P_j}\leq b_j$ for every $j\in[q]$.
Every normalized submodular function with marginal values in $\{0,1\}$ is a matroid-rank function, so every binary submodular valuation $v_i$ is the rank function of a matroid on $M$.
Similarly, for $\{1,k\}$-submodular valuations, subtracting the bundle cardinality isolates an underlying matroid-rank function.

\begin{lemma}\label{lem:rank-decomp}
    For every real $k>1$, a valuation $v_i$ is $\{1,k\}$-submodular if and only if there exists a matroid-rank function $r_i$ on $M$ such that $v_i(S)=\card{S}+(k-1) \cdot r_i(S)$ for all $S\subseteq M$.
\end{lemma}

\begin{proof}
    If $v_i$ is $\{1,k\}$-submodular, then $r_i(S)=(v_i(S)-\card{S})/(k-1)$ is normalized and submodular (since $S\mapsto\card{S}$ is modular and $k>1$) with marginals in $\{0,1\}$, and is therefore a matroid-rank function.
    Conversely, for any matroid-rank function $r_i$, its $\{0,1\}$-marginals imply that $S\mapsto\card{S}+(k-1) \cdot r_i(S)$ is normalized, monotone, and submodular with marginals in $\{1,k\}$.
\end{proof}

For each agent $i\in N$, we denote by $\mathcal{M}_i$ the matroid with rank function $v_i$ in the binary submodular setting and $r_i$ in the $\{1,k\}$-submodular setting, and by $\operatorname{cl}_i$ its closure operator.

\section{MNW for Binary Submodular Valuations}\label{sec:matroid-rank}

In this section, we study the fairness guarantees of MNW allocations for binary submodular valuations, fixing an arbitrarily chosen MNW allocation $\bX=(X_1,\ldots,X_n)$ throughout.
\citet{conf/aaai/BabaioffEF21} established the existence of a specific nonredundant, possibly partial allocation that satisfied EFX and whose utility profile maximized Nash welfare, based on which \citet{conf/wine/CousinsVZ23a} stated that MNW allocations were EFX in this setting.
Unfortunately, this guarantee does not carry over to arbitrary complete MNW allocations.
When positive Nash welfare is unattainable, assigning a redundant good (one with zero removal marginal for its owner) can destroy EFX completely.
Indeed, we consider a three-agent instance on $M=\{g_1,g_2,g_3\}$ with valuations
\begin{equation*}
    \begin{aligned}
        v_1(S)=v_3(S)&=\min\{1,\card{S\cap\{g_1\}}\},\\
        v_2(S)&=\min\{1,\card{S\cap\{g_2,g_3\}}\}.
    \end{aligned}
\end{equation*}
The allocation $(\{g_1,g_2\},\{g_3\},\emptyset)$ maximizes Nash welfare lexicographically.
However, agent $3$ receives utility $0$ while $v_3(\{g_1,g_2\}\setminus\{g_2\})=v_3(\{g_1\}) = 1$, so this MNW allocation fails to be $\alpha$-EFX for any $\alpha>0$.

Surprisingly, redundant goods can violate EFX even when positive Nash welfare is attainable.
Nevertheless, Lemma~\ref{lem:transfer-sum} bounds the number of goods any other bundle can hold outside an agent's matroid closure, which simultaneously yields tight $1/3$-EFX (under positive Nash welfare), $1/2$-MMS, and $1/2$-PMMS guarantees.

\begin{theorem}\label{theorem:binary-mnwefx}\label{thm:mnw-half-mms-pmms}
    Under binary submodular valuations, MNW allocations satisfy the following tight guarantees:
    \begin{enumerate}[label=(\roman*),leftmargin=*,nosep]
        \item Every MNW allocation with positive Nash welfare is $1/3$-EFX, and this approximation guarantee is tight.
        \item Every MNW allocation is $1/2$-MMS and $1/2$-PMMS, and both approximation guarantees are tight.
    \end{enumerate}
\end{theorem}

Remarkably, the following instance simultaneously establishes the tightness of all three bounds.

\begin{example}\label{exp:binary-efx}
    We consider $n=2$ agents and $m=5$ goods $M=\{g_1,g_2,g_3,g_4,g_5\}$ with valuations
    \begin{equation*}
        \begin{aligned}
            v_1(S)&=\min\{1,\card{S\cap\{g_1,g_2,g_3\}}\}+\card{S\cap\{g_4,g_5\}},\\
            v_2(S)&=\card{S\cap\{g_4,g_5\}}.
        \end{aligned}
    \end{equation*}
    Both valuations are rank functions of partition matroids and are therefore binary submodular.
\end{example}

\begin{lemma}\label{lem:binary-efx-tight}
    Example~\ref{exp:binary-efx} admits an MNW allocation with positive Nash welfare that is not $\alpha$-EFX for any $\alpha>1/3$, and neither $\beta$-MMS nor $\beta$-PMMS for any $\beta>1/2$.
\end{lemma}

\begin{proof}
    We consider the allocation $\bX=(X_1,X_2)$ given by $X_1=\{g_1\}$ and $X_2=\{g_2,g_3,g_4,g_5\}$, which yields positive utilities $(v_1(X_1),v_2(X_2))=(1,2)$ and Nash product $2$.
    Under any allocation $\bX'=(X_1',X_2')$, agent $1$ receives at most $2-\card{X_2'\cap\{g_4,g_5\}}$ goods from $\{g_4,g_5\}$ and value at most $1$ from $\{g_1,g_2,g_3\}$.
    Hence, $v_1(X_1')\leq 3-\card{X_2'\cap\{g_4,g_5\}}$, which gives
    \begin{equation*}
        v_1(X_1') \cdot v_2(X_2')
        \leq \card{X_2'\cap\{g_4,g_5\}} \cdot \bigl(3-\card{X_2'\cap\{g_4,g_5\}}\bigr)
        \leq 2.
    \end{equation*}
    Therefore, the maximum Nash product is $2$, confirming that $\bX$ is an MNW allocation with positive Nash welfare.

    For EFX, removing $g_2$ from $X_2$ leaves value $v_1(X_2\setminus\{g_2\})=v_1(\{g_3,g_4,g_5\})=3$, whereas $v_1(X_1)=1$.
    Thus $v_1(X_1)/v_1(X_2\setminus\{g_2\})=1/3$, and $\bX$ is not $\alpha$-EFX for any $\alpha>1/3$.
    For MMS and PMMS, under the bipartition $(\{g_1,g_4\},\{g_2,g_3,g_5\})$ of $M=X_1\cup X_2$, agent $1$ values both bundles at $2$.
    Conversely, since $\{g_4,g_5\}$ contains only two goods, every bipartition of $M$ has a bundle containing at most one good from $\{g_4,g_5\}$ and therefore having value at most $2$ to agent $1$.
    Consequently, $\MMS_1=\mu_1(X_1\cup X_2,2)=2$, and since $v_1(X_1)=1$, the allocation $\bX$ is neither $\beta$-MMS nor $\beta$-PMMS for any $\beta>1/2$.
\end{proof}

We now prove all three matching lower bounds.

\begin{proof}[Proof of Theorem~\ref{theorem:binary-mnwefx}]
    For an arbitrary agent $i\in N$, we have $v_i(\operatorname{cl}_i(X_i))=v_i(X_i)$.
    For every agent $j\neq i$, each good in $X_j\setminus\operatorname{cl}_i(X_i)$ has unit marginal gain over $X_i$, whereas goods in $X_j\cap\operatorname{cl}_i(X_i)$ have zero gain.
    By Lemma~\ref{lem:transfer-sum} applied to any $g\in X_j\setminus\operatorname{cl}_i(X_i)$, we obtain $\card{X_j\setminus\operatorname{cl}_i(X_i)}\leq v_i(X_i)+1$, which also holds trivially when $X_j\subseteq\operatorname{cl}_i(X_i)$.
    By submodularity and monotonicity, every $S\subseteq M$ satisfies
    \begin{equation*}
        \begin{aligned}
            v_i(S)
            &\leq v_i(S\cap\operatorname{cl}_i(X_i))+v_i(S\setminus\operatorname{cl}_i(X_i))\\
            &\leq v_i(X_i)+\card{S\setminus\operatorname{cl}_i(X_i)}.
        \end{aligned}
    \end{equation*}

    For part~(i), when $\bX$ has positive Nash welfare, we have $v_i(X_i)\geq 1$.
    % For $j=i$ and any good $g\in X_i$, monotonicity gives $v_i(X_i\setminus\{g\})\leq v_i(X_i)$.
    For any agent $j\neq i$ and good $g\in X_j$, we have
    \begin{equation*}
        \begin{aligned}
            v_i(X_j\setminus\{g\})
            &\leq v_i(X_i)+\card{X_j\setminus\operatorname{cl}_i(X_i)}\\
            &\leq 2 \cdot v_i(X_i)+1
            \leq 3 \cdot v_i(X_i),
        \end{aligned}
    \end{equation*}
    which implies that $\bX$ is $1/3$-EFX.

    For part~(ii), for any agent subset $N'\subseteq N$ containing $i$, we write $T=\bigcup_{j\in N'}X_j$.
    Since $X_i\subseteq\operatorname{cl}_i(X_i)$ and each $j\in N'\setminus\{i\}$ satisfies $\card{X_j\setminus\operatorname{cl}_i(X_i)}\leq v_i(X_i)+1$ by Lemma~\ref{lem:transfer-sum}, we have
    \begin{equation*}
        \begin{aligned}
            \card{T\setminus\operatorname{cl}_i(X_i)}
            &\leq (\card{N'}-1)\cdot(v_i(X_i)+1)\\
            &<\card{N'}\cdot(v_i(X_i)+1).
        \end{aligned}
    \end{equation*}
    By the pigeonhole principle, in any partition of $T$ into $\card{N'}$ bundles, at least one bundle $P$ contains at most $v_i(X_i)$ goods outside $\operatorname{cl}_i(X_i)$ and thus has value
    \begin{equation*}
        v_i(P)\leq v_i(X_i)+\card{P\setminus\operatorname{cl}_i(X_i)}\leq 2 \cdot v_i(X_i),
    \end{equation*}
    which implies $\mu_i(T,\card{N'})\leq 2 \cdot v_i(X_i)$.
    The choices $N'=N$ and $N'=\{i,j\}$ yield the $1/2$-MMS and $1/2$-PMMS guarantees, respectively.
    Together with the matching upper bounds in Lemma~\ref{lem:binary-efx-tight}, this completes the proof.
\end{proof}

\section{MNW for Bivalued Submodular Valuations}\label{sec:submodular}

In this section, we characterize the fairness guarantees of MNW allocations for bivalued submodular valuations.
Throughout this section, we fix a real ratio $k>1$, a $\{1,k\}$-submodular instance, and an arbitrarily chosen MNW allocation $\bX=(X_1,\ldots,X_n)$.
Unlike binary submodular valuations, every marginal value here lies in $\{1,k\}$ and is thus strictly positive, so Lemma~\ref{lem:transfer-sum} applies to every $i\neq j$ and every good $g\in X_j$.
To translate marginal bounds relative to $X_i$ into standalone bundle values for EFX, MMS, and PMMS, we bound the value of any bundle $S\subseteq M$ in terms of its goods inside and outside $\operatorname{cl}_i(X_i)$.

\begin{lemma}\label{lem:closure-value-bound}
    For any $i\in N$ and $S\subseteq M$, we have
    \begin{equation*}
        \begin{aligned}
            v_i(S)
            &\leq k \cdot \card{S\setminus\operatorname{cl}_i(X_i)}+\card{S\cap\operatorname{cl}_i(X_i)}\\
            &\quad+(k-1) \cdot \min\bigl\{r_i(X_i),\card{S\cap\operatorname{cl}_i(X_i)}\bigr\},
        \end{aligned}
    \end{equation*}
    and $k \cdot \card{S\setminus\operatorname{cl}_i(X_i)}+\card{S\cap\operatorname{cl}_i(X_i)}=\sum_{e\in S}v_i(e\mid X_i)$ whenever $S\cap X_i=\emptyset$.
\end{lemma}

\begin{proof}
    Since $r_i(\operatorname{cl}_i(X_i))=r_i(X_i)$, submodularity and monotonicity of $r_i$ give
    \begin{equation*}
        \begin{aligned}
            r_i(S)
            &\leq r_i(S\setminus\operatorname{cl}_i(X_i))+r_i(S\cap\operatorname{cl}_i(X_i))\\
            &\leq \card{S\setminus\operatorname{cl}_i(X_i)}+\min\bigl\{r_i(X_i),\card{S\cap\operatorname{cl}_i(X_i)}\bigr\}.
        \end{aligned}
    \end{equation*}
    Together with $\card{S}=\card{S\setminus\operatorname{cl}_i(X_i)}+\card{S\cap\operatorname{cl}_i(X_i)}$, Lemma~\ref{lem:rank-decomp} yields the first inequality.
    Finally, by Lemma~\ref{lem:rank-decomp} and the definition of closure, every good $e\notin X_i$ satisfies $v_i(e\mid X_i)=1$ if $e\in\operatorname{cl}_i(X_i)$ and $v_i(e\mid X_i)=k$ otherwise, which gives the second identity whenever $S\cap X_i=\emptyset$.
\end{proof}

\subsection{EFX Guarantee}\label{subsec:efx}

We first establish a tight EFX guarantee for every real $k>1$ by combining Lemmas~\ref{lem:transfer-sum} and~\ref{lem:closure-value-bound}.

\begin{theorem}\label{thm:tight-efx}
    For every real $k>1$, every MNW allocation in a $\{1,k\}$-submodular instance is $k/(2k-1)$-EFX, and the approximation guarantee is tight.
\end{theorem}

\begin{proof}[Proof of the EFX guarantee]
    % For $i=j$ and any good $g\in X_i$, monotonicity gives $v_i(X_i)\ge v_i(X_i\setminus\{g\})$.
    For any distinct agents $i,j\in N$ and good $g\in X_j$, we set $S=X_j\setminus\{g\}$.
    Since $S\cap X_i=\emptyset$, we have
    \begin{equation*}
        k \cdot \card{S\setminus\operatorname{cl}_i(X_i)}+\card{S\cap\operatorname{cl}_i(X_i)}
        =\sum_{e\in S}v_i(e\mid X_i)
        \leq v_i(X_i),
    \end{equation*}
    where the equality holds by Lemma~\ref{lem:closure-value-bound} and the inequality holds by Lemma~\ref{lem:transfer-sum}.
    Moreover, since $r_i(X_i)\leq\card{X_i}$, Lemma~\ref{lem:rank-decomp} gives $v_i(X_i)=\card{X_i}+(k-1) \cdot r_i(X_i)\geq k \cdot r_i(X_i)$, and hence
    \begin{equation*}
        \begin{aligned}
            &(k-1) \cdot \min\bigl\{r_i(X_i),\card{S\cap\operatorname{cl}_i(X_i)}\bigr\}\\
            &\quad\leq (k-1) \cdot r_i(X_i)
            \leq \frac{k-1}{k} \cdot v_i(X_i).
        \end{aligned}
    \end{equation*}
    By Lemma~\ref{lem:closure-value-bound}, it follows that
    \begin{equation*}
        v_i(X_j\setminus\{g\})
        \leq v_i(X_i)+\frac{k-1}{k} \cdot v_i(X_i)
        =\frac{2k-1}{k} \cdot v_i(X_i),
    \end{equation*}
    so $v_i(X_i)\ge \frac{k}{2k-1} \cdot v_i(X_j\setminus\{g\})$, proving that $\bX$ is $k/(2k-1)$-EFX.
\end{proof}

To establish tightness, we use the following two-agent family, which also yields a PMMS upper bound in Section~\ref{subsec:mms-pmms}.

\begin{example}\label{exp:bivalued-efx-tight}
    For a real $k>1$ and positive integers $r$ and $b$, we consider an instance with $n=2$ agents and $r+b$ goods under the $\{1,k\}$-submodular valuations
    \begin{equation*}
        v_1(S)=\card{S}+(k-1) \cdot \min\{\card{S},r\},
        \qquad
        v_2(S)=k \cdot \card{S}.
    \end{equation*}
\end{example}

Choosing $b=\lfloor kr\rfloor+1$ in Example~\ref{exp:bivalued-efx-tight} gives MNW allocations whose EFX ratios approach $k/(2k-1)$ as $r\to\infty$, proving tightness (see Appendix~\ref{app:bivalued-efx-tight}).
Letting $k\to\infty$ then yields the tight uniform $1/2$-EFX guarantee.

\subsection{MMS and PMMS Guarantees}\label{subsec:mms-pmms}

We next characterize the tight MMS and PMMS guarantees of MNW allocations for $\{1,k\}$-submodular valuations for every real $k>1$.
For MMS, the tight approximation factor $\gamma(k)$ admits a clean closed form for $k\geq 2$, namely
\begin{equation*}
    \gamma(k)=\frac{k}{2k+\lfloor k/2\rfloor-1}
    \qquad\text{for all }k\geq 2,
\end{equation*}
whereas for $1<k<2$ it is given by an explicit finite formula in Appendix~\ref{app:bivalued-mms-small} satisfying $\gamma(k)\geq 1/k>1/2$.
For PMMS, with $R=\lceil 1/(k-1)\rceil$ denoting the smallest integer satisfying $(k-1)R\geq 1$, the approximation factor admits a single closed form for all $k>1$:
\begin{equation*}
    \alpha(k)
    =\min\left\{\frac{kR}{kR+1},\frac{k+1}{2k}\right\}.
\end{equation*}

\begin{theorem}\label{thm:bivalued-mms-pmms}
    For every real $k>1$, every MNW allocation in a $\{1,k\}$-submodular instance is $\gamma(k)$-MMS and $\alpha(k)$-PMMS, and both approximation guarantees are tight.
\end{theorem}

As $k\to\infty$, we have $\gamma(k)\to 2/5$ and $\alpha(k)\to 1/2$, which establishes the uniform bounds summarized in Table~\ref{tab:mnw-fairness}.

\paragraph{Proof Overview.}
The complete proof of Theorem~\ref{thm:bivalued-mms-pmms} is deferred to Appendix~\ref{app:bivalued-mnw-mms-pmms}, where all share bounds rely on the closure value estimate in Lemma~\ref{lem:closure-value-bound}.
For MMS when $1<k<2$, Lemma~\ref{lem:transfer-sum} together with a single-good swap constrains the counts of goods inside and outside $\operatorname{cl}_i(X_i)$, and a comparison between available supply counts and MMS demand counts yields $\gamma(k)$.
For MMS when $k\geq 2$, we assign additive weights to goods according to whether they lie inside or outside $\operatorname{cl}_i(X_i)$ and average these weights over an MMS partition.
When this bound is insufficient, we adjust the outside weight to an integer and use integrality to find a bundle with sufficiently small value.
A single parallel-class construction with multiplicative price comparisons establishes MMS tightness across all $k>1$.
For PMMS, the sum of Lemma~\ref{lem:closure-value-bound} across the two parts of a bipartition bounds $2 \cdot \mu_i(X_i\cup X_j,2)$ and combines with a pairwise Nash-product inequality to yield $\alpha(k)$, whose two terms are matched by Example~\ref{exp:bivalued-efx-tight} and a four-good parallel-class instance.

\section{MMS Allocations from Matroid Rank}\label{sec:algorithmic-mms}

In this section, we move beyond MNW and design algorithms that compute an MMS allocation for every integer $k\geq 2$, and a $1/\sqrt{2}$-MMS allocation for every real $k>1$.
Throughout this section, we fix $k>1$ and write $v_i(S)=\card{S}+(k-1) \cdot r_i(S)$ via Lemma~\ref{lem:rank-decomp}.
For any real $\lambda\geq 1$, we define the auxiliary valuation $v_i^{(\lambda)}(S)=\card{S}+(\lambda-1) \cdot r_i(S)$ and denote by $\MMS_i^{(\lambda)}$ agent $i$'s maximin share under $v_i^{(\lambda)}$, so that $v_i^{(k)}=v_i$.
We refer to the independent sets selected by our algorithm as \emph{independent cores}; proofs omitted below appear in Appendix~\ref{app:algorithmic-proofs}.

\paragraph{Algorithm Overview.}
For an integer ratio $d\ge 2$, once an agent $i$ receives an independent core $I_i$ in $\mathcal{M}_i$, each good in $I_i$ contributes value $d$ and every additional good contributes at least $1$, so reaching a target utility reduces to a minimum bundle size determined solely by $\card{I_i}$ (Section~\ref{subsec:completion-costs}).
Because feasible core-size vectors form an integral polymatroid, a greedy routine with matroid-intersection feasibility checks minimizes the total completion cost over all disjoint cores (Section~\ref{subsec:greedy-cores}).
We apply this routine in two stages: first on $n$ copies of each agent's matroid with binary search to compute every $\MMS_i^{(d)}$, and then once across all $n$ agents to obtain disjoint cores of total completion cost at most $m$, which extend directly to an MMS allocation (Section~\ref{subsec:integer-mms}).
Finally, for an arbitrary real ratio $k>1$, this algorithm at the adjacent integer $d\in\{\lfloor k\rfloor,\lceil k\rceil\}$ closest in ratio to $k$ yields a $1/\sqrt{2}$-MMS allocation (Section~\ref{subsec:real-mms}).

\subsection{Completion Costs and Feasible Core Sizes}\label{subsec:completion-costs}

For any integer $d\ge 1$ and nonnegative integer target $T$, the \emph{completion cost} of an independent core of size $x\in\mathbb{Z}_{\ge 0}$ is defined as $c(T,x)=\max\{x,T-(d-1)x\}$.
Since a core of size $x$ contributes value $dx$ and every additional good contributes at least $1$, $c(T,x)$ is the smallest bundle size guaranteeing value at least $T$ once a core of size $x$ is fixed, and its marginal savings $c(T,\ell-1)-c(T,\ell)$ are nonincreasing in $\ell$.

To handle both $n$ identical copies of a single agent and the $n$ original agents $N$ uniformly, we fix a nonempty finite index set $A$ (taking $A=[n]$ for the $n$ copies or $A=N$ for the original agents), where each $i\in A$ is associated with a matroid $\mathcal{M}_i$ on $M$, rank function $r_i$, valuation $v_i^{(d)}(S)=\card{S}+(d-1) \cdot r_i(S)$, and target $T_i\in\mathbb{Z}_{\ge 0}$.

\begin{lemma}\label{lem:threshold-feasibility}
    A partition $(P_i)_{i\in A}$ of $M$ with $v_i^{(d)}(P_i)\ge T_i$ for all $i\in A$ exists if and only if there are pairwise disjoint independent sets $(I_i)_{i\in A}$ with $\sum_{i\in A}c(T_i,\card{I_i})\le m$.
\end{lemma}

An integer vector $\mathbf{x}\in\mathbb{Z}_{\ge 0}^A$ is called \emph{feasible} if there exist pairwise disjoint subsets $(I_i)_{i\in A}$ such that $I_i$ is independent in $\mathcal{M}_i$ and $\card{I_i}=x_i$ for every $i\in A$.
For any $A'\subseteq A$, we write $R_A(A')$ for the maximum total cardinality of pairwise disjoint independent sets for the indices in $A'$.
By Edmonds' matroid-union theorem, we have
\begin{equation*}
    R_A(A')
    =\min_{S\subseteq M}\left\{\card{M\setminus S}+\sum_{i\in A'}r_i(S)\right\}.
\end{equation*}
We also define the associated fractional core-size region
\begin{equation*}
    \mathcal{P}_A
    =\left\{\mathbf{x}\in\mathbb{R}_{\ge 0}^A:
    \sum_{i\in A'}x_i\le R_A(A')
    \text{ for every }A'\subseteq A\right\}.
\end{equation*}

\begin{lemma}\label{lem:size-polymatroid}
    The region $\mathcal{P}_A$ is an integral polymatroid, and its integer points coincide with the feasible size vectors.
\end{lemma}

\subsection{Greedy Selection of Independent Cores}\label{subsec:greedy-cores}

In our applications, each $i\in A$ has target $T_i$ and completion cost $c_i(x)=c(T_i,x)$.
More generally, we state Algorithm~\ref{alg:mincompletion} for arbitrary discretely convex functions $c_i:\{0,\ldots,m\}\to\mathbb{R}_{\ge 0}$, whose marginal savings $c_i(\ell-1)-c_i(\ell)$ are nonincreasing in $\ell$.
The algorithm scans all positive marginal savings in nonincreasing order and greedily increments $x_i$ whenever feasibility is maintained.

\begin{algorithm}[!htb]
    \caption{Greedy independent-core selection}\label{alg:mincompletion}
    \KwIn{Matroids $(\mathcal{M}_i)_{i\in A}$, discretely convex costs $(c_i)_{i\in A}$}
    \KwOut{Disjoint independent sets minimizing $\sum_{i\in A}c_i(\card{I_i})$}
    Initialize $x_i\leftarrow 0$ for every $i\in A$\;
    Order all $(i,\ell)\in A\times[m]$ with positive saving $c_i(\ell-1)-c_i(\ell)$ in nonincreasing order\;
    \ForEach{pair $(i,\ell)$ in this order}{
        \If{increasing $x_i$ by $1$ remains feasible}{
            $x_i\leftarrow x_i+1$\;
        }
    }
    Realize $\mathbf{x}$ by disjoint sets $(I_i)_{i\in A}$ with $I_i$ independent in $\mathcal{M}_i$ and $\card{I_i}=x_i$\;
    \Return $(I_i)_{i\in A}$\;
\end{algorithm}

To compare Algorithm~\ref{alg:mincompletion} against fractional core sizes, we represent each core size $x_i$ by $m$ unit slots $(i,1),\ldots,(i,m)$ with marginal savings $w_i(\ell)=c_i(\ell-1)-c_i(\ell)$.
We define the fractional slot region
\begin{equation*}
    \mathcal{Q}_A=\left\{\mathbf{y}\in[0,1]^{A\times[m]}:
    \left(\sum_{\ell=1}^m y_i(\ell)\right)_{i\in A}\in\mathcal{P}_A\right\}
\end{equation*}
and the fractional cost $C_A(\mathbf{y})=\sum_{i\in A}\bigl(c_i(0)-\sum_{\ell=1}^m w_i(\ell) \cdot y_i(\ell)\bigr)$, where $y_i(\ell)$ denotes the $(i,\ell)$ coordinate of $\mathbf{y}$.

\begin{lemma}\label{lem:mincompletion-optimality}
    The sets $(I_i)_{i\in A}$ returned by Algorithm~\ref{alg:mincompletion} minimize $\sum_{i\in A}c_i(x_i)$ over $\mathcal{P}_A\cap\mathbb{Z}_{\ge 0}^A$ and satisfy $\sum_{i\in A}c_i(\card{I_i})\leq C_A(\mathbf{y})$ for every $\mathbf{y}\in\mathcal{Q}_A$.
\end{lemma}

Every feasibility check and the final realization of $\mathbf{x}$ run in polynomial time via matroid intersection.

\subsection{MMS Allocations for Integer $k$}\label{subsec:integer-mms}

Our algorithm proceeds in two stages using Lemma~\ref{lem:threshold-feasibility} and Algorithm~\ref{alg:mincompletion}.
First, for any agent $i\in N$, integer $d\ge 1$, and target $T\in\{0,\ldots,dm\}$, taking $A=[n]$ with $n$ copies of $\mathcal{M}_i$ and cost $x\mapsto c(T,x)$ in Algorithm~\ref{alg:mincompletion} returns the minimum total cost $\operatorname{OPT}_i(T)$.
Since the $n$ copies represent the bundles of a partition, Lemmas~\ref{lem:threshold-feasibility} and~\ref{lem:mincompletion-optimality} imply that $\MMS_i^{(d)}\ge T$ if and only if $\operatorname{OPT}_i(T)\le m$, so binary search over $\{0,\ldots,dm\}$ finds $\MMS_i^{(d)}$ in polynomial time.

Second, for $A=N$ with targets $T_i=\MMS_i^{(d)}$ and costs $c_i(x)=c(\MMS_i^{(d)},x)$, applying Algorithm~\ref{alg:mincompletion} to $(\mathcal{M}_i)_{i\in N}$ returns disjoint cores $(I_i)_{i\in N}$ of minimum total cost $\operatorname{OPT}=\sum_{i\in N}c_i(\card{I_i})$.
The average slot usage across each agent's $n$-copy solution lies in $\mathcal{Q}_N$ and bounds $\operatorname{OPT}$.

\begin{lemma}\label{lem:averaging-completion}
    The minimum joint completion cost satisfies $\operatorname{OPT}\le \frac{1}{n} \cdot \sum_{i\in N}\operatorname{OPT}_i(\MMS_i^{(d)})$.
\end{lemma}

\begin{proof}
    For each agent $i$, let $x_i(1),\ldots,x_i(n)$ be the core sizes in an optimal $n$-copy solution at target $\MMS_i^{(d)}$.
    Define $y_i(\ell)=\card{\{t\in[n]:x_i(t)\geq\ell\}}/n$ for every $\ell\in[m]$, so $\bar x_i:=\sum_{\ell=1}^m y_i(\ell)=\sum_{t=1}^n x_i(t)/n$.
    The disjoint copy cores satisfy $\sum_{t=1}^n x_i(t)\leq\card{M\setminus S}+n\cdot r_i(S)$ for every $S\subseteq M$.
    Dividing by $n$ and summing over any $N'\subseteq N$ gives
    \begin{equation*}
        \begin{aligned}
            \sum_{i\in N'}\bar x_i
            &\leq\frac{\card{N'}}{n}\cdot\card{M\setminus S}+\sum_{i\in N'}r_i(S)\\
            &\leq\card{M\setminus S}+\sum_{i\in N'}r_i(S).
        \end{aligned}
    \end{equation*}
    Minimizing the right-hand side over $S$ yields $\sum_{i\in N'}\bar x_i\leq R_N(N')$, so $\bar{\mathbf{x}}\in\mathcal{P}_N$ and $\mathbf{y}\in\mathcal{Q}_N$.
    Averaging the telescoping identity $c_i(x_i(t))=c_i(0)-\sum_{\ell=1}^{x_i(t)}w_i(\ell)$ gives
    \begin{equation*}
        \begin{aligned}
            C_N(\mathbf{y})
            &=\frac{1}{n}\cdot\sum_{i\in N}\sum_{t=1}^n c_i(x_i(t))\\
            &=\frac{1}{n}\cdot\sum_{i\in N}\operatorname{OPT}_i(\MMS_i^{(d)}).
        \end{aligned}
    \end{equation*}
    Lemma~\ref{lem:mincompletion-optimality} gives $\operatorname{OPT}\leq C_N(\mathbf{y})$, proving the claim.
\end{proof}

Since $\operatorname{OPT}_i(\MMS_i^{(d)})\le m$ for every $i\in N$, Lemma~\ref{lem:averaging-completion} gives $\operatorname{OPT}\le m$, so Lemma~\ref{lem:threshold-feasibility} extends $(I_i)_{i\in N}$ to an MMS allocation under $v_i^{(d)}$.

\begin{theorem}\label{thm:algorithmic-exact-mms}
    For every integer $k\geq 2$, an MMS allocation in a $\{1,k\}$-submodular instance can be computed in polynomial time.
\end{theorem}

\begin{proof}
    Setting $d=k$ in the construction above gives an MMS allocation; it remains to bound the running time.
    The case $m=0$ is immediate, so assume $m\geq 1$.
    Computing all $n$ benchmarks by binary search over $\{0,\ldots,km\}$ requires $O(n\log(km))$ calls to Algorithm~\ref{alg:mincompletion}, followed by one call to select the joint cores.
    Each call processes $O(nm)$ pairs and uses matroid-intersection checks on a ground set of size $O(nm)$.
    Since rank queries can be simulated using $r_i(S)=(v_i(S)-\card{S})/(k-1)$, the algorithm runs in polynomial time.
\end{proof}
\subsection{Extension to Arbitrary Real $k$}\label{subsec:real-mms}

Finally, for an arbitrary real ratio $k>1$, we compute an exact MMS allocation under $v_i^{(d)}$ at the adjacent integer $d\in\{\lfloor k\rfloor,\lceil k\rceil\}$ that maximizes $\min\{d,k\}/\max\{d,k\}$.
A pointwise comparison between $v_i^{(k)}$ and $v_i^{(d)}$ yields an approximation ratio of $\beta(k)=\max\{\lfloor k\rfloor/k,\,k/\lceil k\rceil\}$, whose minimum over all $k>1$ is $1/\sqrt{2}$ (attained at $k=\sqrt{2}$).

\begin{theorem}\label{thm:algorithmic-rounded-mms}
    For every real $k>1$, a $1/\sqrt{2}$-MMS allocation in a $\{1,k\}$-submodular instance can be computed using $\operatorname{poly}(n,m,\log(k))$ value queries and arithmetic operations (and in polynomial time for rational $k$).
\end{theorem}

\section{Conclusion and Open Problems}\label{sec:conclusion}

In this paper, we established tight EFX, PMMS, and MMS guarantees for MNW allocations under binary and bivalued submodular valuations, highlighting how submodularity and zero marginal values shape the fairness of MNW relative to the additive setting.
Beyond MNW, we showed that the matroid-rank decomposition enables polynomial-time computation of MMS allocations for every integer $k\ge 2$ and yields $1/\sqrt{2}$-MMS allocations for all real $k>1$.
Several natural directions remain for future work.
First, it remains open whether MMS allocations always exist for $\{1,k\}$-submodular valuations with noninteger $k>1$.
Second, it would be interesting to explore whether tie-breaking among MNW allocations can strengthen these fairness guarantees.

\bibliography{MNW}

\newpage
\appendix

\section{Missing Proofs for Section~\ref{sec:submodular}}\label{app:bivalued-proofs}\label{app:bivalued-mnw-mms-pmms}

\subsection{Two-Agent MNW Family and Tightness}\label{app:bivalued-efx-tight}

We first determine when assigning $r$ goods to agent $1$ and $b$ goods to agent $2$ in Example~\ref{exp:bivalued-efx-tight} maximizes Nash welfare, and then deduce both EFX tightness for Theorem~\ref{thm:tight-efx} and the first PMMS upper bound for Theorem~\ref{thm:bivalued-mms-pmms}.

\begin{lemma}\label{lem:two-agent-family-mnw}
    In Example~\ref{exp:bivalued-efx-tight}, whenever $r-1\leq b\leq kr+1$, any allocation $\bX=(X_1,X_2)$ with $\card{X_1}=r$ and $\card{X_2}=b$ is an MNW allocation.
\end{lemma}

\begin{proof}
    Since $r,b\geq 1$, the allocation $\bX$ gives both agents positive utility, so lexicographic MNW optimality reduces to maximizing the Nash product over all allocations $\bX'=(X_1',X_2')$.
    For any allocation $\bX'=(X_1',X_2')$ with $t=\card{X_1'}\in\{0,\ldots,r+b\}$, the Nash product depends only on $t$, and we denote it by $F(t)=v_1(X_1') \cdot v_2(X_2')$:
    \begin{equation*}
        F(t)=
        \begin{cases}
            k^2t(r+b-t), & 0\le t\le r,\\
            k(t+(k-1)r)(r+b-t), & r\le t\le r+b.
        \end{cases}
    \end{equation*}
    For every integer $1\leq d\leq r$, the condition $b\geq r-1$ gives
    \begin{equation*}
        F(r)-F(r-d)=k^2d(b-r+d)\geq 0.
    \end{equation*}
    Similarly, for every integer $1\leq d\leq b$, the condition $b\leq kr+1$ gives
    \begin{equation*}
        F(r)-F(r+d)=kd(kr+d-b)\geq 0.
    \end{equation*}
    Thus, $F(t)$ attains its maximum at $t=r$, which implies that $\bX$ is an MNW allocation.
\end{proof}

For EFX tightness in Theorem~\ref{thm:tight-efx}, the choice $b=\lfloor kr\rfloor+1$ for any integer $r\ge 1$ satisfies $r-1<b\leq kr+1$, so any allocation $\bX=(X_1,X_2)$ with $\card{X_1}=r$ and $\card{X_2}=b$ is MNW by Lemma~\ref{lem:two-agent-family-mnw}.
Here $v_1(X_1)=kr$, while removing any good $g\in X_2$ leaves $\card{X_2\setminus\{g\}}=\lfloor kr\rfloor\geq r$ goods of value $v_1(X_2\setminus\{g\})=\lfloor kr\rfloor+(k-1)r$, so
\begin{equation*}
    \frac{v_1(X_1)}{v_1(X_2\setminus\{g\})}
    =\frac{kr}{\lfloor kr\rfloor+(k-1)r}
    \longrightarrow \frac{k}{2k-1}
\end{equation*}
as $r\to\infty$ (with equality whenever $kr\in\mathbb{Z}$).
For every $\alpha\in(k/(2k-1),1]$, a sufficiently large $r$ drives this ratio strictly below $\alpha$, so $\bX$ is not $\alpha$-EFX.

For the first PMMS term $kR/(kR+1)$ in Theorem~\ref{thm:bivalued-mms-pmms}, recall that $R=\lceil 1/(k-1)\rceil\geq 1$ satisfies $(k-1)R\geq 1$, so $(r,b)=(R,R+2)$ satisfies $R-1<R+2\leq kR+1$.
By Lemma~\ref{lem:two-agent-family-mnw}, any allocation $\bX=(X_1,X_2)$ with $\card{X_1}=R$ and $\card{X_2}=R+2$ is MNW and gives $v_1(X_1)=kR$.
A split of the $2R+2$ goods into two bundles of $R+1$ goods gives value $kR+1$ to both bundles, whereas every bipartition has a bundle of at most $R+1$ goods and value at most $kR+1$ to agent $1$.
Hence $\mu_1(M,2)=kR+1$, and $\bX$ is not $\alpha$-PMMS for any $\alpha>kR/(kR+1)$.

In the remainder of this appendix, we prove Theorem~\ref{thm:bivalued-mms-pmms}, fixing a real ratio $k>1$, a $\{1,k\}$-submodular instance, and an arbitrarily chosen MNW allocation $\bX=(X_1,\ldots,X_n)$.

\subsection{MMS Guarantee}\label{app:bivalued-mms-small}
In this subsection, we establish the tight $\gamma(k)$-MMS guarantee of Theorem~\ref{thm:bivalued-mms-pmms} for all real $k>1$.
We first introduce the bundle-count notation shared across this subsection and Appendix~\ref{appsubsec:bivalued-pmms}, derive a general cardinality bound and a single-good swap bound, and analyze the regime $k\geq 2$.
For $1<k<2$, we then define $\gamma(k)$ and prove the corresponding MMS guarantee.
Finally, a unified family of MNW instances shows that the factor $\gamma(k)$ is tight across all $k>1$.

For any fixed agent $i\in N$ and any bundle $P\subseteq M$, we write $x=\card{P\setminus\operatorname{cl}_i(X_i)}$ and $y=\card{P\cap\operatorname{cl}_i(X_i)}$ for the numbers of goods in $P$ outside and inside $\operatorname{cl}_i(X_i)$, respectively.
For any nonnegative integers $t,x,y$, we define
\begin{align*}
    \Phi(t,x,y)
    &=kx+y+(k-1) \cdot \min\{t,y\}\\
    &=\min\bigl\{k(x+y),\,kx+y+(k-1)t\bigr\}.
\end{align*}
By Lemma~\ref{lem:closure-value-bound}, every bundle $P\subseteq M$ satisfies $v_i(P)\leq\Phi(r_i(X_i),x,y)$.
We call $kx+y$ the \emph{closure weight} of $P$, which is additive across disjoint bundles.
For every agent $j\neq i$, Lemmas~\ref{lem:transfer-sum} and~\ref{lem:closure-value-bound} bound the closure weight of $X_j$ by $v_i(X_i)+k$, sharpened to $v_i(X_i)+1$ whenever $X_j$ contains a good inside $\operatorname{cl}_i(X_i)$.

Lemma~\ref{lem:transfer-sum} also yields an elementary cardinality-based MMS upper bound valid for every real $k>1$.

\begin{lemma}\label{lem:bivalued-mnw-cardinality-mms}
    For every real $k>1$ and every agent $i\in N$, we have $\MMS_i\leq k \cdot \lfloor v_i(X_i)\rfloor$.
\end{lemma}

\begin{proof}
    For any agent $i\in N$, because every marginal value is at least $1$, we have $\card{X_i}\leq\lfloor v_i(X_i)\rfloor$, and Lemma~\ref{lem:transfer-sum} gives $\card{X_j}\leq\lfloor v_i(X_i)\rfloor+1$ for every $j\neq i$ (trivially when $X_j=\emptyset$).
    Therefore, we obtain
    \begin{align*}
        \card{M}
        &\leq\lfloor v_i(X_i)\rfloor+(n-1) \cdot \bigl(\lfloor v_i(X_i)\rfloor+1\bigr)\\
        &<n \cdot \bigl(\lfloor v_i(X_i)\rfloor+1\bigr),
    \end{align*}
    so every $n$-partition of $M$ contains a bundle with at most $\lfloor v_i(X_i)\rfloor$ goods and value at most $k \cdot \lfloor v_i(X_i)\rfloor$.
\end{proof}

We next establish a single-good swap bound for all $k>1$, used in both our MMS and PMMS proofs.

\begin{lemma}\label{lem:swap-bound}
    For any real $k>1$ and distinct agents $i,j\in N$, if $\card{X_i}>r_i(X_i)$ and $X_j\setminus\operatorname{cl}_i(X_i)\neq\emptyset$, then
    \begin{align*}
        &k \cdot \card{X_j\setminus\operatorname{cl}_i(X_i)}+\card{X_j\cap\operatorname{cl}_i(X_i)}\\
        &\quad\leq v_j(X_j)
        \leq v_i(X_i)+k-1
        \leq k \cdot \card{X_i}.
    \end{align*}
\end{lemma}

\begin{proof}
    Because $\card{X_i}>r_i(X_i)$, some good in $X_i$ can be removed without reducing $r_i(X_i)$ or altering $\operatorname{cl}_i(X_i)$, decreasing agent $i$'s utility by $1$.
    A swap of this good for any outside good $g\in X_j\setminus\operatorname{cl}_i(X_i)$ increases agent $i$'s utility by $k-1$.
    That outside good must have removal marginal $k$ for agent $j$, because a removal marginal of $1$ would leave agent $j$ no worse off while strictly increasing agent $i$'s utility, contradicting MNW optimality.
    Since agent $j$ gains at least $1$ from the incoming good, MNW optimality yields
    \begin{equation*}
        \bigl(v_i(X_i)+k-1\bigr) \cdot \bigl(v_j(X_j)-k+1\bigr)
        \leq v_i(X_i) \cdot v_j(X_j),
    \end{equation*}
    which rearranges to $v_j(X_j)\leq v_i(X_i)+k-1$.
    By Lemma~\ref{lem:rank-decomp} and $\card{X_i}\geq r_i(X_i)+1$, we also have
    \begin{equation*}
        v_i(X_i)+k-1
        =\card{X_i}+(k-1) \cdot \bigl(r_i(X_i)+1\bigr)
        \leq k \cdot \card{X_i}.
    \end{equation*}
    Finally, by submodularity, the removal marginals in $X_j$ sum to at most $v_j(X_j)$.
    Since every outside good in $X_j\setminus\operatorname{cl}_i(X_i)$ has removal marginal $k$ and every inside good has removal marginal at least $1$, the leftmost inequality follows.
\end{proof}

When $k\geq 2$, we refine Lemma~\ref{lem:bivalued-mnw-cardinality-mms} via Lemma~\ref{lem:closure-value-bound} and an integer reweighting argument.

\begin{lemma}\label{lem:bivalued-mnw-mms-guarantee}
    For every real $k\geq 2$ and every agent $i\in N$, we have $\MMS_i\leq 2 \cdot v_i(X_i)+(\lfloor k/2\rfloor-1) \cdot r_i(X_i)$.
\end{lemma}

\begin{proof}
    We consider an arbitrary agent $i\in N$ and an MMS partition $\bP=(P_1,\ldots,P_n)$ for agent $i$.
    If $v_i(X_i)=0$, then Lemma~\ref{lem:bivalued-mnw-cardinality-mms} gives $\MMS_i=0$, so we assume $\card{X_i}\geq 1$.
    We set $L=\lfloor k/2\rfloor \cdot r_i(X_i)+2 \cdot (\card{X_i}-r_i(X_i))$.
    By Lemma~\ref{lem:closure-value-bound}, it suffices to find a bundle $P\in\bP$ whose closure weight is at most $k \cdot r_i(X_i)+L$, since such a bundle has value at most
    \begin{align*}
        &k \cdot r_i(X_i)+L+(k-1) \cdot r_i(X_i)\\
        &\quad=2 \cdot v_i(X_i)+(\lfloor k/2\rfloor-1) \cdot r_i(X_i).
    \end{align*}

    We assume for contradiction that every bundle in $\bP$ has closure weight strictly greater than $k \cdot r_i(X_i)+L$.
    By additivity of the closure weight, some allocated bundle $X_j$ also exceeds $k \cdot r_i(X_i)+L$.
    Because $\card{X_i}\geq 1$ and $\lfloor k/2\rfloor\geq 1$, we have $L\geq\card{X_i}-r_i(X_i)+1$ and hence $v_i(X_i)+1\leq k \cdot r_i(X_i)+L$.
    Thus $j\neq i$ (as $X_i$ has weight $\card{X_i}\leq v_i(X_i)$), and $X_j$ contains only outside goods (since any $X_j$ intersecting $\operatorname{cl}_i(X_i)$ has weight at most $v_i(X_i)+1$).
    It follows that
    \begin{align*}
        k \cdot r_i(X_i)+L
        &<k \cdot \card{X_j}
        \leq v_i(X_i)+k\\
        &=k \cdot r_i(X_i)+\card{X_i}-r_i(X_i)+k,
    \end{align*}
    which implies $\card{X_i}-r_i(X_i)\leq L-(\card{X_i}-r_i(X_i))<k$.
    Consequently, $r_i(X_i)<\card{X_j}<r_i(X_i)+2$, so $\card{X_j}=r_i(X_i)+1$ and $L<k$.

    We now assign integer weight $w=\min\{\lfloor k\rfloor,L+1\}$ to each good outside $\operatorname{cl}_i(X_i)$ and weight $1$ to each good inside $\operatorname{cl}_i(X_i)$, and claim that $v_i(X_i)<w \cdot (r_i(X_i)+1)$.
    For the first candidate $\lfloor k\rfloor$, since $\card{X_i}\geq 1$, $k-\lfloor k\rfloor<1$, and $L<k$ is an integer, we have
    \begin{align*}
        &(k-\lfloor k\rfloor) \cdot r_i(X_i)+\card{X_i}-r_i(X_i)\\
        &\quad< r_i(X_i)+2 \cdot \bigl(\card{X_i}-r_i(X_i)\bigr)
        \leq L\leq\lfloor k\rfloor,
    \end{align*}
    which rearranges to $v_i(X_i)<\lfloor k\rfloor \cdot (r_i(X_i)+1)$.
    For the second candidate $L+1$, direct expansion gives
    \begin{align*}
        &(L+1) \cdot \bigl(r_i(X_i)+1\bigr)-v_i(X_i)\\
        &\quad=\bigl(\lfloor k/2\rfloor \cdot r_i(X_i)-1\bigr) \cdot \bigl(r_i(X_i)-1\bigr)\\
        &\qquad+\bigl(2 \cdot r_i(X_i)+1\bigr) \cdot \bigl(\card{X_i}-r_i(X_i)\bigr)\\
        &\qquad+\bigl(2\lfloor k/2\rfloor+2-k\bigr) \cdot r_i(X_i)>0,
    \end{align*}
    because the first term is nonnegative and equals $1$ when $r_i(X_i)=0$, while the last term is strictly positive for $r_i(X_i)\geq 1$ since $k<2\lfloor k/2\rfloor+2$.
    Hence $v_i(X_i)<w \cdot (r_i(X_i)+1)$.

    For every $j\neq i$, if $X_j\cap\operatorname{cl}_i(X_i)=\emptyset$, then Lemma~\ref{lem:transfer-sum} and $\card{X_i}-r_i(X_i)<k$ force $\card{X_j}\leq r_i(X_i)+1$, so its $w$-weight is at most $w \cdot (r_i(X_i)+1)$.
    When $X_j\cap\operatorname{cl}_i(X_i)\neq\emptyset$, the inequality $w\leq k$ gives
    \begin{align*}
        &w \cdot \card{X_j\setminus\operatorname{cl}_i(X_i)}+\card{X_j\cap\operatorname{cl}_i(X_i)}\\
        &\quad\leq v_i(X_i)+1
        < w \cdot \bigl(r_i(X_i)+1\bigr)+1,
    \end{align*}
    so its integer $w$-weight is again at most $w \cdot (r_i(X_i)+1)$.
    Agent $i$'s own bundle has $w$-weight 
    $$\card{X_i}\leq v_i(X_i)<w \cdot (r_i(X_i)+1).$$
    By additivity, some bundle $P\in\bP$ has integer $w$-weight at most $w \cdot (r_i(X_i)+1)-1$, which forces $\card{P\setminus\operatorname{cl}_i(X_i)}\leq r_i(X_i)$.
    Since $w\leq\min\{k,L+1\}$, the closure weight of $P$ is at most
    \begin{align*}
        &w \cdot \bigl(r_i(X_i)+1\bigr)-1+(k-w) \cdot r_i(X_i)\\
        &\quad=k \cdot r_i(X_i)+w-1
        \leq k \cdot r_i(X_i)+L,
    \end{align*}
    leading to a contradiction.
\end{proof}

\paragraph{Exact Factor and Guarantee for $1<k<2$.}

For nonnegative integers $t$ and $s$ with $kt+s\geq 1$, we write $B=\lfloor kt+s\rfloor+1$ and $R=\lceil 1/(k-1)\rceil$.
When $1<k<2$, we have $(k-1)R<k$, and we call a pair $(t,s)$ \emph{admissible} if $kt+s\geq 1$, $B>k(t+s)$ whenever $s>0$, and
\begin{equation*}
    \bigl(k-(k-1)R\bigr)t+s<R \cdot
    \begin{cases}
        k, & s=0,\\
        1, & s>0.
    \end{cases}
\end{equation*}
There are finitely many admissible pairs because $k-(k-1)R>0$, and every admissible pair with $s>0$ satisfies $s<R$ and hence $(k-1)s<1$.
For each such $(t,s)$, the set $F$ of \emph{supply pairs} consists of $(0,B)$ and $(t+1,\max\{0,s-1\})$, together with $(x,\lfloor k(t-x)\rfloor+1)$ for integers $1\leq x\leq t$ when $s=0$ (we also use the $s=0$ supply pairs in our matching construction for $k\geq 2$).

We let $u:[0,t+1]\to\mathbb{R}_{\geq 0}$ denote the concave upper boundary of $\operatorname{conv}(F)$.
From left to right, the supply sizes $x+y$ never increase, so $x+u(x)$ is nonincreasing and $u$ is continuous and strictly decreasing on $[0,t+1]$ with $u(0)=B$ and $u(t+1)=\max\{0,s-1\}$.
A convex combination of supply pairs strictly exceeds a pair $(x,y)\in\mathbb{Z}_{\geq 0}^2$ in both coordinates if and only if $x\leq t$ and $y<u(x)$.
Since $\Phi(t,x,y)$ is nondecreasing in $y$ and the largest integer strictly below $u(x)$ is $\lceil u(x)\rceil-1$ (even when $u(x)$ is an integer), we define
\begin{align*}
    T(t,s)&=\max_{x\in\{0,\ldots,t\}}\bigl\{\Phi\bigl(t,x,\lceil u(x)\rceil-1\bigr)\bigr\},\\
    \gamma(k)&=\min_{(t,s)\text{ admissible}}\left\{\frac{kt+s}{T(t,s)}\right\}.
\end{align*}

We next prove via a reflection argument that a single demand pair captures any convex combination of demand pairs dominated by a supply mixture.

\begin{lemma}\label{lem:one-demand-pair}
    For any $1<k<2$, admissible $(t,s)$, and $\tau\in\mathbb{R}$, if a supply mixture strictly exceeds a mixture of $(x,y)\in\mathbb{Z}_{\geq 0}^2$ with $\Phi(t,x,y)\geq\tau$ componentwise, then $T(t,s)\geq\tau$.
\end{lemma}

\begin{proof}
    We refer to any pair $(x,y)\in\mathbb{Z}_{\geq 0}^2$ with $\Phi(t,x,y)\geq\tau$ as a demand point.
    Equivalently, $(x,y)$ satisfies
    \begin{equation*}
        k(x+y)\geq\tau
        \qquad\text{and}\qquad
        kx+y\geq\tau-(k-1)t.
    \end{equation*}
    We assume for contradiction that $T(t,s)<\tau$, so no demand point lies strictly below $u$ at any integer $x\in\{0,\ldots,t\}$.
    In particular, since $t+s<B=u(0)$ and $\Phi(t,0,t+s)=kt+s$, we have $\tau>T(t,s)\geq kt+s$.

    The lower boundary of the convex hull of all demand points is convex and piecewise linear, flat from $x=\lceil\tau/k\rceil$ onward.
    By the assumed strict dominance and the strict decrease of $u$, this lower boundary lies strictly below $u$ at some point in $(0,t+1)$.
    At $x=0$, the minimum height of a demand point is an integer, so the lower boundary at $x=0$ is attained at a demand point and hence is at least $u(0)$.
    Moreover, since $(k-1)s<1$ and $k(x+y)\geq\tau>kt+s$, both $kt$ and $k(t+s-1)$ are less than $\tau$, so every demand point has size at least $\max\{t+1,t+s\}$.
    At $x=t+1$, every convex combination of demand points therefore has height at least $\max\{0,s-1\}=u(t+1)$.

    Since the vertical gap between $u$ and the lower boundary is piecewise linear and nonpositive at both endpoints $0$ and $t+1$, its positive maximum is attained at a vertex in $(0,t+1)$.
    It cannot occur at a vertex of the lower boundary, which would be a demand point lying strictly below $u$.
    Hence an interior vertex $(x_0,y_0)\in F$ of $u$ (with $1\leq x_0\leq t$) lies strictly above some lower edge connecting two demand points $(x_1,y_1)$ and $(x_2,y_2)$ with $x_1<x_0<x_2$.
    This forces $s=0$, because for $s>0$ the boundary $u$ is a single line segment with no interior vertices.

    We consider the reflection $(x_1+x_2-x_0,\,y_1+y_2-y_0)\in\mathbb{Z}^2$ of $(x_0,y_0)$ about the midpoint of the lower edge.
    Its horizontal coordinate lies strictly between $x_1$ and $x_2$, and it lies strictly below that edge.
    Since $(x_1,y_1)$ lies on or above $u$ and $x+u(x)$ is nonincreasing, we have $x_1+y_1\geq x_1+u(x_1)\geq x_0+y_0$ and in particular $y_1>y_0$, so the reflected point has nonnegative integer coordinates and size at least $x_2+y_2$.
    Furthermore, $kx_2+y_2>kx_0+y_0$: indeed, $kx_0+y_0\leq kt+1<k(t+1)$, so if $x_2\geq t+1$ then $kx_2+y_2\geq k(t+1)>kx_0+y_0$, while if $x_2<t+1$ then $(x_2,y_2)$ lies on or above $u$, hence on or above the chord from $(x_0,y_0)$ to $(t+1,0)$, whose weight exceeds $kx_0+y_0$ at $x_2>x_0$.
    The reflected point therefore has weight greater than $kx_1+y_1$.
    It thus satisfies both demand inequalities and lies strictly below the lower edge, a contradiction.
\end{proof}

We now establish the guarantee $v_i(X_i)\geq\gamma(k) \cdot \MMS_i$ for $1<k<2$.
First, the parameter pair $(R,0)$ has $B\geq R+2$ and satisfies $1/(R+1)+R/B<1$, so $(1,R)$ lies strictly below the chord joining $(0,B)$ and $(R+1,0)$, giving $T(R,0)\geq\Phi(R,1,R)=k(R+1)$ and hence $\gamma(k)^{-1}\geq 1+1/R$.
For any agent $i\in N$, Lemma~\ref{lem:bivalued-mnw-cardinality-mms} handles $v_i(X_i)=0$, so we assume $v_i(X_i)\geq 1$ and $\MMS_i/v_i(X_i)>1+1/R$, with $B=\lfloor v_i(X_i)\rfloor+1$.

By the shared closure weight bounds and Lemma~\ref{lem:swap-bound} (with $k<2$), the mean closure weight across $\bX$ is at most $v_i(X_i)+k$ when $\card{X_i}=r_i(X_i)$, and at most $v_i(X_i)+1$ when $\card{X_i}>r_i(X_i)$.
Because $\Phi(r_i(X_i),x,y)\leq kx+y+(k-1) \cdot r_i(X_i)$, an average across an MMS partition bounds $\MMS_i$ by $v_i(X_i)+(k-1) \cdot r_i(X_i)+k$ when $\card{X_i}=r_i(X_i)$, and by $v_i(X_i)+(k-1) \cdot r_i(X_i)+1$ when $\card{X_i}>r_i(X_i)$.
Together with $\MMS_i/v_i(X_i)>1+1/R$, these bounds yield the admissibility cutoff for $(r_i(X_i),\,\card{X_i}-r_i(X_i))$, which forces $\card{X_i}-r_i(X_i)<R$ and thus $(k-1) \cdot (\card{X_i}-r_i(X_i))<1$ whenever $\card{X_i}>r_i(X_i)$.
Because $\bX$ and an MMS partition $\bP$ partition $M$, they have identical mean counts $(x,y)$, and every bundle in $\bP$ satisfies $\Phi(r_i(X_i),x,y)\geq\MMS_i$.
For an admissible parameter pair, placing every allocated bundle on or below $u$ (strictly in both coordinates for $X_i$, since $\card{X_i}<B$) lets Lemma~\ref{lem:one-demand-pair} yield $T(r_i(X_i),\,\card{X_i}-r_i(X_i))\geq\MMS_i$.

We first treat the admissible cases $\card{X_i}=r_i(X_i)$, or $\card{X_i}>r_i(X_i)$ with $B>k \cdot \card{X_i}$.
In both cases, every allocated bundle with $x=0$ satisfies $y\leq B$.
When $\card{X_i}=r_i(X_i)$, Lemma~\ref{lem:transfer-sum} gives $x\leq r_i(X_i)+1$, forces $y=0$ at $x=r_i(X_i)+1$, and gives $y\leq\lfloor k \cdot (r_i(X_i)-x)\rfloor+1$ for $1\leq x\leq r_i(X_i)$, so every allocated bundle lies on or below $u$.
When $\card{X_i}>r_i(X_i)$ and $B>k \cdot \card{X_i}$, both endpoints $(0,B)$ and $(r_i(X_i)+1,\,\card{X_i}-r_i(X_i)-1)$ of the supply segment have closure weight at least $v_i(X_i)+k-1$, so by Lemma~\ref{lem:swap-bound} it suffices to verify $x\leq r_i(X_i)+1$.
We assume for contradiction that some bundle $X_j$ has $x\geq r_i(X_i)+2$.
Then Lemma~\ref{lem:swap-bound} gives
\begin{equation*}
    \card{X_j}\leq v_i(X_i)+k-1-(k-1)x<\card{X_i},
\end{equation*}
which forces $\card{X_i}-r_i(X_i)\geq 2$.
By Lemma~\ref{lem:transfer-sum} applied toward agent $j$, every allocated bundle contained in $\operatorname{cl}_i(X_i)$ has size at most
\begin{equation*}
    v_j(X_j)+1\leq k \cdot (\card{X_i}-1)+1<B,
\end{equation*}
and hence at most $\lfloor v_i(X_i)\rfloor$.
Every bundle in $\bX$ then has closure weight at most $v_i(X_i)+k-1$.
Since $(k-1)R<k<2\leq\card{X_i}-r_i(X_i)$, averaging across $\bP$ yields
\begin{equation*}
    \MMS_i\leq v_i(X_i)+(k-1) \cdot \bigl(r_i(X_i)+1\bigr)<(1+1/R) \cdot v_i(X_i),
\end{equation*}
a contradiction.
Every allocated bundle therefore lies on or below $u$, so Lemma~\ref{lem:one-demand-pair} yields $T(r_i(X_i),\,\card{X_i}-r_i(X_i))\geq\MMS_i$.
It remains to handle the case $\card{X_i}>r_i(X_i)$ with $B\leq k \cdot \card{X_i}$.
The shifted parameter pair $(\card{X_i},0)$ meets the $s=0$ admissibility cutoff because
\begin{align*}
    &\bigl(k-(k-1)R\bigr) \cdot \card{X_i}\\
    &\quad<\bigl(k-(k-1)R\bigr) \cdot r_i(X_i)+\card{X_i}-r_i(X_i)\\
    &\quad<R<kR.
\end{align*}
Since $(k-1) \cdot (\card{X_i}-r_i(X_i))<1$, we have $B\leq k \cdot \card{X_i}<v_i(X_i)+1<B+1$, so the left supply endpoint for $(\card{X_i},0)$ has height $\lfloor k \cdot \card{X_i}\rfloor+1=B+1$.
When $1$ is added to every inside count in both partitions, every allocated bundle with $x=0$ has $y+1\leq B+1$ (strictly for $X_i$), while for $x>0$ Lemma~\ref{lem:swap-bound} gives $kx+y\leq k \cdot \card{X_i}$, forcing $x\leq\card{X_i}$ and $y+1\leq\lfloor k \cdot (\card{X_i}-x)\rfloor+1$.
Since $\card{X_i}-r_i(X_i)\geq 1$, each shifted MMS bundle satisfies $\Phi(\card{X_i},x,y+1)\geq\Phi(r_i(X_i),x,y)+k\geq\MMS_i+k$, so Lemma~\ref{lem:one-demand-pair} gives $T(\card{X_i},0)\geq\MMS_i+k$.
Since $\MMS_i\leq k \cdot v_i(X_i)$ by Lemma~\ref{lem:bivalued-mnw-cardinality-mms} and $k \cdot \card{X_i}<v_i(X_i)+1$, we obtain
\begin{equation*}
    \frac{T(\card{X_i},0)}{k \cdot \card{X_i}}
    \geq\frac{\MMS_i+k}{k \cdot \card{X_i}}
    >\frac{\MMS_i}{v_i(X_i)},
\end{equation*}
completing the proof that $v_i(X_i)\geq\gamma(k) \cdot \MMS_i$.

\paragraph{Unified Matching Instances.}
We now construct matching MNW instances covering both the $s=0$ branch for all real $k>1$ (with any integer $t\geq 1$) and the $s>0$ branch for $1<k<2$ (with $B\geq kt+s+k-1$).
In our baseline allocation $\bX$, agent $1$ receives $t+s$ inside goods, achieving utility $v_1(X_1)=kt+s$.
Her matroid $\mathcal{M}_1$ is the direct sum of a uniform matroid of rank $t$ on the inside goods and a separate rank-one parallel class on the assigned outside goods of each other agent.
Every other agent $j\neq 1$ receives a bundle with counts $(x_j,y_j)\in F$ and has an additive valuation: an agent with $x_j>0$ values her $x_j$ assigned outside goods at $k$ and all other goods at $1$, whereas an agent with $x_j=0$ values all $B$ of her assigned inside goods at $k$ and all other goods at $1$.

To verify that $\bX$ is an MNW allocation, we consider any competing allocation $\bX'$ giving every agent positive utility, and introduce the outside-class transfer factor
\begin{equation*}
    p=
    \begin{cases}
        1+(k-1)/\bigl(v_1(X_1)+1\bigr), & s=0,\\
        1+(k-1)/v_1(X_1), & s>0.
    \end{cases}
\end{equation*}
For each agent $j\neq 1$, we have $v_j(X_j)\geq v_1(X_1)$, and agent $j$ already holds all of her value-$k$ goods under $\bX$.
We first show that $v_j(X_j')/v_j(X_j)\leq (1+1/v_1(X_1))^{\card{X_j'}-\card{X_j}}$, sharpened to $(1+1/v_1(X_1))^{\card{X_j'}-\card{X_j}}/p$ whenever agent $1$ takes an outside good from her.
When $\card{X_j'}\geq\card{X_j}$, Bernoulli's inequality yields
\begin{align*}
    \frac{v_j(X_j')}{v_j(X_j)}
    &\leq 1+\frac{\card{X_j'}-\card{X_j}}{v_1(X_1)}
    \leq \bigl(1+1/v_1(X_1)\bigr)^{\card{X_j'}-\card{X_j}}.
\end{align*}
When $\card{X_j'}<\card{X_j}$, either $v_j(X_j)\leq v_1(X_1)+1$ and $v_j(X_j')\leq v_j(X_j)+\card{X_j'}-\card{X_j}$, or all goods in $X_j$ have value $k$ for agent $j$ with $\card{X_j}\leq v_1(X_1)+1$ (giving ratio at most $1+(\card{X_j'}-\card{X_j})/\card{X_j}$).
In either case, Bernoulli's inequality for $(1+1/v_1(X_1))^{-1}=1-1/(v_1(X_1)+1)$ gives
\begin{align*}
    \frac{v_j(X_j')}{v_j(X_j)}
    &\leq 1+\frac{\card{X_j'}-\card{X_j}}{v_1(X_1)+1}
    \leq \bigl(1+1/v_1(X_1)\bigr)^{\card{X_j'}-\card{X_j}}.
\end{align*}
If agent $1$ takes an outside good from $X_j$, then $v_j(X_j')\leq v_j(X_j)-k+1+\card{X_j'}-\card{X_j}$, and we need
\begin{align*}
    &p \cdot \bigl(v_j(X_j)-k+1+\card{X_j'}-\card{X_j}\bigr)\\
    &\quad\leq v_j(X_j) \cdot \bigl(1+1/v_1(X_1)\bigr)^{\card{X_j'}-\card{X_j}}.
\end{align*}
For $s>0$, an outside owner has $v_j(X_j)=v_1(X_1)+k-1=p \cdot v_1(X_1)$, so the bound reduces to $1+(\card{X_j'}-\card{X_j})/v_1(X_1)\leq (1+1/v_1(X_1))^{\card{X_j'}-\card{X_j}}$, which holds for all integers $\card{X_j'}-\card{X_j}$ by Bernoulli's inequality.
For $s=0$, a comparison of consecutive terms shows that $(v_j(X_j)-k+1+d) \cdot (1+1/v_1(X_1))^{-d}$ is maximized over integers $d$ with $v_j(X_j)-k+1+d>0$ when $v_j(X_j)-k+1+d\in[v_1(X_1),\,v_1(X_1)+1]$.
Since $v_j(X_j)\leq v_1(X_1)+k$, a maximizing integer $d\geq 0$ exists, and at this maximizer we have
\begin{align*}
    p \cdot \bigl(v_j(X_j)-k+1+d\bigr)
    &\leq v_j(X_j)+d\\
    &\leq v_j(X_j) \cdot \bigl(1+1/v_1(X_1)\bigr)^d,
\end{align*}
establishing the extra factor $1/p$ for every size change.

For agent $1$, we let $x'$ denote the number of distinct outside parallel classes represented in $X_1'$, so $r_1(X_1')-t\leq x'$.
When $s=0$ and $\card{X_1'}\leq\card{X_1}$, the rank cannot increase, so
\begin{align*}
    \frac{v_1(X_1')}{v_1(X_1)}
    &\leq 1+\frac{\card{X_1'}-\card{X_1}}{v_1(X_1)}\\
    &\leq \bigl(1+1/v_1(X_1)\bigr)^{\card{X_1'}-\card{X_1}} \cdot p^{x'}.
\end{align*}
When $s=0$ and $\card{X_1'}\geq\card{X_1}+1$, we have $(1+1/v_1(X_1))^{\card{X_1'}-\card{X_1}}\geq 1+1/v_1(X_1)$ and $(p-1)(1+1/v_1(X_1))=(k-1)/v_1(X_1)$, so Bernoulli's inequality on $p^{x'}$ gives
\begin{align*}
    &\bigl(1+1/v_1(X_1)\bigr)^{\card{X_1'}-\card{X_1}} \cdot p^{x'}\\
    &\quad\geq \bigl(1+1/v_1(X_1)\bigr)^{\card{X_1'}-\card{X_1}} \cdot \bigl(1+x'(p-1)\bigr)\\
    &\quad\geq 1+\frac{\card{X_1'}-\card{X_1}+(k-1)x'}{v_1(X_1)}
    \geq \frac{v_1(X_1')}{v_1(X_1)}.
\end{align*}
When $s>0$, we have $1<k<2$ and $p=(2-k)+(k-1)(1+1/v_1(X_1))$.
For every integer $d$, induction on $x'\geq 0$ establishes the bound
\begin{equation*}
    \bigl(1+1/v_1(X_1)\bigr)^d \cdot p^{x'}
    \geq 1+\frac{d+(k-1)x'}{v_1(X_1)}:
\end{equation*}
the base case $x'=0$ is Bernoulli's inequality, and the inductive step combines the bounds at $d$ and $d+1$ with weights $2-k$ and $k-1$.
The choice $d=\card{X_1'}-\card{X_1}$ gives $v_1(X_1')/v_1(X_1)\leq (1+1/v_1(X_1))^{\card{X_1'}-\card{X_1}} \cdot p^{x'}$.
In the product of utility ratios across all agents, the size changes sum to $\sum_{j\in N}(\card{X_j'}-\card{X_j})=0$ while each of the $x'$ outside classes represented in $X_1'$ contributes one owner factor $1/p$, proving $\prod_{j\in N}v_j(X_j')\leq\prod_{j\in N}v_j(X_j)$ and confirming that $\bX$ is an MNW allocation.

Finally, for any integer pair $(x,y)\in\mathbb{Z}_{\geq 0}^2$ strictly dominated in both coordinates by a convex combination of $F$, strict slack permits rational supply weights (even for irrational $k$) with a common denominator $q$, so a block of $q$ owners supplies at least $qx+1$ outside goods and $qy+1$ inside goods.
Together with agent $1$, $\max\{t+1,x,y\}$ copies of this block yield $n>t+1$ agents, at least $nx$ outside goods, and at least $ny$ inside goods.
We list the outside goods grouped by parallel class and deal the first $nx$ cyclically across $n$ bundles.
Because each outside class has size $x_j\leq t+1<n$, no class repeats within a bundle, so every bundle receives $x$ outside goods from distinct classes.
Once $y$ inside goods are added to each bundle and leftover goods are distributed arbitrarily, every bundle achieves value at least $\Phi(t,x,y)$, giving $\MMS_1\geq\Phi(t,x,y)$.

\begin{proof}[Proof of Theorem~\ref{thm:bivalued-mms-pmms} \textup{(MMS)}]
    For $1<k<2$, the upper-bound analysis above shows $v_i(X_i)\geq\gamma(k) \cdot \MMS_i$.
    For tightness, we apply the unified construction to an admissible pair $(t,s)$ attaining $\gamma(k)$ and an integer $x\in\{0,\ldots,t\}$ attaining $T(t,s)$, with $y=\lceil u(x)\rceil-1$, which gives $\MMS_1\geq T(t,s)$ (in particular, at $k=1+1/r$ for integer $r\geq 2$, the pair $(r,0)$ together with Lemma~\ref{lem:bivalued-mnw-cardinality-mms} gives $\gamma(k)=1/k$).
    For $k\geq 2$, Lemma~\ref{lem:bivalued-mnw-mms-guarantee} together with $r_i(X_i)\leq v_i(X_i)/k$ yields the $k/(2k+\lfloor k/2\rfloor-1)$-MMS guarantee.
    For tightness, the unified $s=0$ construction with $t=1$ (so $v_1(X_1)=k$ and $B=\lfloor k\rfloor+1$) and the pair $(x,y)=(1,\lfloor k/2\rfloor)$ satisfies the strict inequality
    \begin{equation*}
        \frac{1}{2}+\frac{\lfloor k/2\rfloor}{\lfloor k\rfloor+1}<1,
    \end{equation*}
    so a convex combination of $(2,0)$ and $(0,\lfloor k\rfloor+1)$ strictly exceeds $(1,\lfloor k/2\rfloor)$ in both coordinates, yielding $\MMS_1\geq\Phi(1,1,\lfloor k/2\rfloor)=2k+\lfloor k/2\rfloor-1$.
\end{proof}

For $k\geq 2$, the tight MMS factor equals $1/2$ on $[2,4)$, remains strictly greater than $2/5$ for every $k$, and converges to $2/5$ as $k\to\infty$.

\subsection{PMMS Guarantee}\label{appsubsec:bivalued-pmms}

Recall that in Section~\ref{subsec:mms-pmms}, we defined $R=\lceil 1/(k-1)\rceil$ and $\alpha(k)=\min\{kR/(kR+1),(k+1)/(2k)\}$.
For $1<k<2$, we have $R\ge 2$ and $(k-1)R\ge 1$, so $kR\ge 3$, while $(k+1)/(2k)>3/4$ throughout this range.
Hence the minimum of $\alpha(k)$ over $1<k<2$ is $3/4$, attained uniquely at $k=3/2$ (where $R=2$).
For $k\ge 2$, we have $R=1$, simplifying $\alpha(k)$ to $\min\{k/(k+1),(k+1)/(2k)\}$, and as $k\to\infty$, $\alpha(k)\to 1/2$.
Furthermore, $\alpha(k)$ exhibits a downward jump at each $k=1+1/q$ for integer $q\ge 1$, where $R$ drops from $q+1$ to $q$.

Note that the tightness of the first term $kR/(kR+1)$ was established via Example~\ref{exp:bivalued-efx-tight} in Appendix~\ref{app:bivalued-efx-tight}, and the second term $(k+1)/(2k)$ is matched for every $k>1$ by a four-good parallel-class instance.

\begin{example}\label{exp:bivalued-pmms-parallel-tight}
    For a real $k>1$, we consider an instance with $n=2$ agents and four goods $\{x_1,x_2,z_1,z_2\}$.
    For agent $1$, the rank function $r_1$ corresponds to the matroid in which $x_1,x_2$ are parallel while $z_1,z_2$ are independent of each other and of $\{x_1,x_2\}$:
    \begin{equation*}
        r_1(S)=\min\{1,\card{S\cap\{x_1,x_2\}}\}+\card{S\cap\{z_1,z_2\}}.
    \end{equation*}
    For agent $2$, the rank function $r_2$ corresponds to the matroid in which $x_1,x_2$ are loops and $z_1,z_2$ are independent:
    \begin{equation*}
        r_2(S)=\card{S\cap\{z_1,z_2\}}.
    \end{equation*}
    Each valuation is given by $v_i(S)=\card{S}+(k-1) \cdot r_i(S)$ for $i\in\{1,2\}$, so both valuations are $\{1,k\}$-submodular.
\end{example}

\begin{lemma}\label{lem:bivalued-pmms-parallel-tight}
    For every real $k>1$, the instance in Example~\ref{exp:bivalued-pmms-parallel-tight} admits an MNW allocation that is not $\alpha$-PMMS for any $\alpha>(k+1)/(2k)$.
\end{lemma}

\begin{proof}
    We consider the allocation $\bX=(X_1,X_2)$ with $X_1=\{x_1,x_2\}$ and $X_2=\{z_1,z_2\}$, which gives $v_1(X_1)=k+1$, $v_2(X_2)=2k$, and Nash product $2k(k+1)$.
    In any competing allocation $\bX'=(X_1',X_2')$, the two goods $\{z_1,z_2\}$ contribute $2k$ in total and the two goods $\{x_1,x_2\}$ contribute at most $k+1$ in total, so $v_1(X_1')+v_2(X_2')\leq 3k+1$.
    Moreover, $v_1(X_1')\leq k+1$ when $r_1(X_1')\leq 1$, and $v_1(X_1')\geq 2k$ when $r_1(X_1')\geq 2$.
    Hence every competing allocation satisfies
    \begin{align*}
        &v_1(X_1') \cdot v_2(X_2')
        \leq v_1(X_1') \cdot \bigl(3k+1-v_1(X_1')\bigr)\\
        &=2k(k+1)-\bigl(v_1(X_1')-k-1\bigr) \cdot \bigl(v_1(X_1')-2k\bigr)\\
        &\leq 2k(k+1),
    \end{align*}
    confirming that $\bX$ is an MNW allocation.

    On the other hand, agent $1$ can partition $M$ into $\{x_1,z_1\}$ and $\{x_2,z_2\}$, yielding value $2k$ for both bundles, whereas any bipartition contains a bundle of at most two goods and hence value at most $2k$.
    Thus, $\mu_1(M,2)=2k$.
    Because $X_1\cup X_2=M$, agent $1$'s PMMS ratio under $\bX$ is $(k+1)/(2k)$, so $\bX$ is not $\alpha$-PMMS for any $\alpha>(k+1)/(2k)$.
\end{proof}

We now prove the matching $\alpha(k)$-PMMS lower bound.

\begin{lemma}\label{lem:bivalued-pmms-guarantee}
    For every real $k>1$, every MNW allocation in a $\{1,k\}$-submodular instance is $\alpha(k)$-PMMS.
\end{lemma}

\begin{proof}
    For any two distinct agents $i,j\in N$, we set $\mu=\mu_i(X_i\cup X_j,2)$.
    If $X_j=\emptyset$, then $\mu\le v_i(X_i)$, while if $X_i=\emptyset$, lexicographic MNW optimality forces $\card{X_j}\le 1$ and hence $\mu=0=v_i(X_i)$.
    We therefore assume $X_i,X_j\ne\emptyset$ and write $d=\card{X_j}-\card{X_i}$ and $x=\card{X_j\setminus\operatorname{cl}_i(X_i)}$.

    We assume for contradiction that $v_i(X_i)<\alpha(k) \cdot \mu$.
    For an optimal bipartition $(P_1,P_2)$ of $X_i\cup X_j$ for agent $i$, MNW optimality against the allocations replacing $(X_i,X_j)$ by $(P_1,P_2)$ and $(P_2,P_1)$ gives $v_i(X_i) \cdot v_j(X_j)\ge \mu \cdot v_j(P_2)$ and $v_i(X_i) \cdot v_j(X_j)\ge \mu \cdot v_j(P_1)$.
    The sum of these two bounds, combined with submodularity and the unit lower bound on marginals, yields
    \begin{align*}
        2 \cdot v_i(X_i) \cdot v_j(X_j)
        &\geq \mu \cdot \bigl(v_j(P_1)+v_j(P_2)\bigr)\\
        &\geq \mu \cdot v_j(X_i\cup X_j)\\
        &\geq \mu \cdot \bigl(v_j(X_j)+\card{X_i}\bigr).
    \end{align*}
    Since $\alpha(k)\leq (k+1)/(2k)$, the assumption $v_i(X_i)<\alpha(k) \cdot \mu$ requires $v_j(X_j)>k \cdot \card{X_i}$.
    By Lemma~\ref{lem:swap-bound}, either $\card{X_i}=r_i(X_i)$ or $X_j\subseteq\operatorname{cl}_i(X_i)$.
    In either case, every subset $S\subseteq X_i\cup X_j$ with $\card{S}\leq\card{X_i}$ has value at most $v_i(X_i)$: when $\card{X_i}=r_i(X_i)$ we have $v_i(S)\leq k \cdot \card{S}\leq k \cdot \card{X_i}=v_i(X_i)$, and when $X_j\subseteq\operatorname{cl}_i(X_i)$ we have $r_i(S)\leq r_i(X_i)$ and hence $v_i(S)\leq\card{X_i}+(k-1) \cdot r_i(X_i)=v_i(X_i)$.
    Since $\mu>v_i(X_i)$, both $P_1$ and $P_2$ must contain at least $\card{X_i}+1$ goods, forcing $d\geq 2$.
    Furthermore, $X_j$ must intersect $\operatorname{cl}_i(X_i)$, because otherwise Lemma~\ref{lem:transfer-sum} gives $k \cdot (\card{X_j}-1)\leq v_i(X_i)\leq k \cdot \card{X_i}$, contradicting $d\geq 2$.
    When one good in $X_j\cap\operatorname{cl}_i(X_i)$ is omitted in Lemma~\ref{lem:transfer-sum}, we obtain $d-1\leq (k-1) \cdot (r_i(X_i)-x)$, while summing Lemma~\ref{lem:closure-value-bound} over $(P_1,P_2)$ gives
    \begin{equation*}
        2\mu\leq 2 \cdot v_i(X_i)+d+(k-1)x.
    \end{equation*}

    Since $d\geq 2$, we have $r_i(X_i)-x\geq 1$.
    If $R\geq 2$, then $k-1<1/(R-1)$ gives $r_i(X_i)-x>(R-1)(d-1)$, so integrality yields
    \begin{align*}
        r_i(X_i)-x
        &\geq (R-1)(d-1)+1\\
        &=\frac{Rd+(R-2)(d-2)}{2}
        \geq\frac{Rd}{2}.
    \end{align*}
    If instead $d>2 \cdot (r_i(X_i)-x)/R$, then $R=1$ and integrality gives $2 \cdot (r_i(X_i)-x)\leq d-1\leq (k-1) \cdot (r_i(X_i)-x)$, forcing $k\geq 3$ and $d\leq 1+(k-1) \cdot (r_i(X_i)-x)\leq k \cdot (r_i(X_i)-x)$.
    Because $2k(k-1)/(k+1)\geq k$ for $k\geq 3$, both cases imply
    \begin{align*}
        d
        &\leq\max\left\{\frac{2}{R},\,\frac{2k(k-1)}{k+1}\right\} \cdot \bigl(r_i(X_i)-x\bigr)\\
        &=2k \cdot \bigl(\alpha(k)^{-1}-1\bigr) \cdot \bigl(r_i(X_i)-x\bigr).
    \end{align*}
    The coefficient $2k \cdot (\alpha(k)^{-1}-1)$ is at least $k-1$ for every $k>1$ (since $2/R>k-1$ when $R\geq 2$ or $2\leq k\leq 3$, and $2k(k-1)/(k+1)\geq k>k-1$ when $k\geq 3$).
    Consequently,
    \begin{equation*}
        2\mu-2 \cdot v_i(X_i)
        \leq d+(k-1)x
        \leq 2k \cdot \bigl(\alpha(k)^{-1}-1\bigr) \cdot r_i(X_i).
    \end{equation*}
    Since $k \cdot r_i(X_i)\leq v_i(X_i)$, we obtain $v_i(X_i)\geq\alpha(k) \cdot \mu$, contradicting our assumption.
\end{proof}

Appendix~\ref{app:bivalued-efx-tight} together with Lemmas~\ref{lem:bivalued-pmms-parallel-tight} and~\ref{lem:bivalued-pmms-guarantee} establishes the tight $\alpha(k)$-PMMS guarantee, completing the proof of Theorem~\ref{thm:bivalued-mms-pmms}.

\section{Proofs for Section~\ref{sec:algorithmic-mms}}\label{app:algorithmic-proofs}

\subsection{Core Feasibility and Greedy Selection}\label{app:size-polymatroid}

We first prove the core-feasibility equivalence, the polymatroid characterization of feasible core sizes, and the optimality of Algorithm~\ref{alg:mincompletion}.

\begin{proof}[Proof of Lemma~\ref{lem:threshold-feasibility}]
    For necessity, given a partition $(P_i)_{i\in A}$ of $M$ with $v_i^{(d)}(P_i)\ge T_i$ for all $i\in A$, we select a basis $I_i$ of each $P_i$ in $\mathcal{M}_i$.
    Since $\card{I_i}=r_i(P_i)$ and $\card{P_i}+(d-1) \cdot \card{I_i}=v_i^{(d)}(P_i)\ge T_i$, we have $c(T_i,\card{I_i})\le\card{P_i}$, so $(I_i)_{i\in A}$ satisfies
    \begin{equation*}
        \sum_{i\in A}c(T_i,\card{I_i})\le\sum_{i\in A}\card{P_i}=m.
    \end{equation*}

    For sufficiency, given pairwise disjoint independent sets $(I_i)_{i\in A}$ with $\sum_{i\in A}c(T_i,\card{I_i})\le m$, we have $c(T_i,\card{I_i})\ge\card{I_i}$ for every $i\in A$ and hence
    \begin{equation*}
        \sum_{i\in A}\bigl(c(T_i,\card{I_i})-\card{I_i}\bigr)
        \le m-\sum_{i\in A}\card{I_i}.
    \end{equation*}
    There are enough unassigned goods to extend each core $I_i$ to a bundle of size $c(T_i,\card{I_i})$, and any leftover goods can be assigned arbitrarily.
    Each resulting bundle $P_i\supseteq I_i$ has rank at least $\card{I_i}$, so
    \begin{equation*}
        v_i^{(d)}(P_i)\ge c(T_i,\card{I_i})+(d-1) \cdot \card{I_i}\ge T_i. \qedhere
    \end{equation*}
\end{proof}

\begin{proof}[Proof of Lemma~\ref{lem:size-polymatroid}]
    From its maximization definition, $R_A$ is clearly normalized, nondecreasing, and integer-valued.
    To verify submodularity, for any $A_1,A_2\subseteq A$ we choose subsets $M_1,M_2\subseteq M$ attaining the minima defining $R_A(A_1)$ and $R_A(A_2)$, respectively.
    We evaluate the matroid-union upper bound for $R_A(A_1\cup A_2)$ at $M_1\cap M_2$ and for $R_A(A_1\cap A_2)$ at $M_1\cup M_2$.
    Complement cardinality is modular on $2^M$, while for each $i\in A_1\cap A_2$ the rank comparison holds by submodularity of $r_i$, and for each $i\in A_1\triangle A_2$ it holds by monotonicity of $r_i$.
    A summation over all terms yields
    \begin{equation*}
        R_A(A_1)+R_A(A_2)\ge R_A(A_1\cup A_2)+R_A(A_1\cap A_2).
    \end{equation*}
    Hence, $R_A$ is an integer polymatroid rank function, and the associated polytope $\mathcal{P}_A$ is integral~\cite{schrijver2003combinatorial}.
    By the definition of $R_A$, every feasible size vector lies in $\mathcal{P}_A$.

    Conversely, for any integer vector $\mathbf{x}\in\mathcal{P}_A$, we truncate each matroid $\mathcal{M}_i$ to rank $x_i$.
    For any subset $M'\subseteq M$, we set $A'=\{i\in A:r_i(M')<x_i\}$.
    Since $\mathbf{x}\in\mathcal{P}_A$, we have
    \begin{equation*}
        \sum_{i\in A'}x_i
        \le R_A(A')
        \le \card{M\setminus M'}+\sum_{i\in A'}r_i(M'),
    \end{equation*}
    which rearranges to
    \begin{equation*}
        \card{M\setminus M'}+\sum_{i\in A}\min\{r_i(M'),x_i\}
        \ge \sum_{i\in A}x_i.
    \end{equation*}
    By Edmonds' matroid-union theorem applied to the truncated matroids, their union has rank $\sum_{i\in A}x_i$.
    Because each truncated matroid has rank at most $x_i$, any independent set of size $\sum_{i\in A}x_i$ in the union must select exactly $x_i$ goods from each $\mathcal{M}_i$, yielding pairwise disjoint independent sets of the prescribed sizes.
    Therefore, the integer points of $\mathcal{P}_A$ are precisely the feasible size vectors.
\end{proof}

\begin{proof}[Proof of Lemma~\ref{lem:mincompletion-optimality}]
    On the ground set $A\times[m]$ of unit slots $(i,\ell)$ with weights $w_i(\ell)=c_i(\ell-1)-c_i(\ell)$, the subsets whose per-coordinate counts form a vector in $\mathcal{P}_A$ constitute the standard unit expansion of an integral polymatroid, and hence form a matroid~\cite[Sections~44.2 and~44.6b]{schrijver2003combinatorial} whose independent-set polytope is precisely $\mathcal{Q}_A$.
    Consequently, the standard greedy algorithm maximizes the linear objective $\sum_{i\in A}\sum_{\ell=1}^m w_i(\ell) \cdot y_i(\ell)$ over all independent sets, and hence over $\mathcal{Q}_A$.
    Setting $y_i(\ell)=0$ whenever $w_i(\ell)<0$ weakly increases the objective while preserving membership in $\mathcal{Q}_A$.
    Since $w_i(\ell)$ is nonincreasing in $\ell$ and feasibility depends only on per-coordinate slot counts, replacing the greedy selections for each $i\in A$ by the prefix $(i,1),\ldots,(i,x_i)$ preserves feasibility and does not decrease the total weight.
    The selected weight for coordinate $i$ is $c_i(0)-c_i(x_i)$, so this greedy procedure coincides with Algorithm~\ref{alg:mincompletion} and minimizes $\sum_{i\in A}c_i(x_i)$ over $\mathcal{P}_A\cap\mathbb{Z}_{\ge 0}^A$.
    Moreover, for every $\mathbf{y}\in\mathcal{Q}_A$ it satisfies
    \begin{equation*}
        \sum_{i\in A}\bigl(c_i(0)-c_i(x_i)\bigr)
        \ge \sum_{i\in A}\sum_{\ell=1}^m w_i(\ell) \cdot y_i(\ell),
    \end{equation*}
    which rearranges to $\sum_{i\in A}c_i(\card{I_i})\le C_A(\mathbf{y})$.
\end{proof}

\paragraph{Matroid-Intersection Implementation.}
Given a candidate vector $\mathbf{x}$, we form the copied ground set $\{(i,g):i\in A,\,g\in M\}$.
The first matroid is the direct sum of the matroids $\mathcal{M}_i$ truncated to ranks $x_i$, and the second is the partition matroid allowing at most one copy of each original good $g\in M$.
Then $\mathbf{x}$ is feasible if and only if a maximum common independent set has cardinality $\sum_{i\in A}x_i$, as this forces every truncated component to attain its full rank $x_i$.
Thus, every feasibility check and the final realization of $\mathbf{x}$ run in polynomial time given rank-oracle access.

\subsection{MMS Allocations for Arbitrary Real Ratios}\label{app:algorithmic-rounded-mms}

\begin{proof}[Proof of Theorem~\ref{thm:algorithmic-rounded-mms}]
    By Lemma~\ref{lem:rank-decomp}, we have $v_i^{(k)}(S)=\card{S}+(k-1) \cdot r_i(S)$ for any real $k>1$.
    We select an adjacent integer such that
    \begin{equation*}
        d^\star\in\arg\max_{d\in\{\lfloor k\rfloor,\lceil k\rceil\}}
        \left\{\frac{\min\{d,k\}}{\max\{d,k\}}\right\}.
    \end{equation*}
    If $d^\star=1$, an even distribution of the goods by size gives every agent at least $\lfloor m/n\rfloor=\MMS_i^{(1)}$.
    Otherwise, we run the exact algorithm of Theorem~\ref{thm:algorithmic-exact-mms} on $v_i^{(d^\star)}$, and in either case we denote the resulting allocation by $\bX=(X_1,\ldots,X_n)$.

    For any reals $p,q\ge 1$ and bundle $S\subseteq M$, both $\card{S}-r_i(S)$ and $r_i(S)$ are nonnegative, so
    \begin{equation*}
        v_i^{(p)}(S)=\bigl(\card{S}-r_i(S)\bigr)+p \cdot r_i(S)\ge\min\{1,p/q\} \cdot v_i^{(q)}(S),
    \end{equation*}
    and the same factor holds for $\MMS_i^{(p)}\ge\min\{1,p/q\} \cdot \MMS_i^{(q)}$ after minimization within partitions and maximization over them.
    Together with $v_i^{(d^\star)}(X_i)\ge\MMS_i^{(d^\star)}$, these two bounds give
    \begin{equation*}
        \begin{aligned}
            v_i^{(k)}(X_i)
            &\ge \min\{1,k/d^\star\} \cdot \MMS_i^{(d^\star)}\\
            &\ge \min\{1,k/d^\star\} \cdot \min\{1,d^\star/k\} \cdot \MMS_i^{(k)}\\
            &= \frac{\min\{d^\star,k\}}{\max\{d^\star,k\}} \cdot \MMS_i^{(k)}.
        \end{aligned}
    \end{equation*}
    Our choice of $d^\star$ therefore achieves ratio $\beta(k)=\max\{\lfloor k\rfloor/k,\,k/\lceil k\rceil\}$, whose minimum on each interval $[a,a+1]$ ($a\in\mathbb{Z}$, $a\ge 1$) is $\sqrt{a/(a+1)}\ge 1/\sqrt{2}$ at $k=\sqrt{a(a+1)}$.

    With arithmetic and value-oracle access to $v_i^{(k)}$, doubling followed by binary search finds $\lfloor k\rfloor$ and $\lceil k\rceil$ in $O(\log(k))$ comparisons, and each rank query uses $r_i(S)=(v_i^{(k)}(S)-\card{S})/(k-1)$.
    When $d^\star\ge 2$, the algorithm of Theorem~\ref{thm:algorithmic-exact-mms} runs $O(\log(d^\star m))$ threshold checks per agent plus one final core selection, where $d^\star\le\lceil k\rceil$, so the total number of operations and queries is polynomial in $n$, $m$, and $\log(k)$.
    For binary-encoded rational $k$, all numbers used have bit length polynomial in the encoding length of $k$ and in $n$ and $m$, giving polynomial bit complexity with oracle calls counted at unit cost.
\end{proof}

% Uncomment the following line if AAAI 2027 requires the reproducibility
% checklist to be included in the same PDF.
% \input{ReproducibilityChecklist.tex}

\end{document}